\documentclass[twocolumn, amsmath,amssymb,aps, pra,
showkeys,showpacs, floatfix, superscriptaddress] {revtex4-2}
\usepackage{times}

\usepackage[usenames,dvipsnames]{color}
\usepackage{bm}
\usepackage{amsmath}
\usepackage{amssymb}
\usepackage{graphicx}
\usepackage{makecell}
\usepackage{longtable}

\usepackage[colorlinks=true,breaklinks=true,allcolors=blue]{hyperref}

\usepackage{tikz}

\usepackage{mathrsfs}
\usepackage{amssymb}
\usepackage{amstext}
\usepackage{mathtools}
\usepackage{color}
\usepackage[english]{babel}
\usepackage{hyperref}
\usepackage{graphicx}
\usepackage{bm}
\usepackage{float}
\usepackage{ulem}
\usepackage{dcolumn}
\usepackage{appendix}
\usepackage{comment} 
\usepackage{url}
\usepackage{blindtext}

\def\be{\begin{eqnarray}}
\def\ee{\end{eqnarray}}
\def\nn{\nonumber}
\usepackage[utf8]{inputenc}

\def\ri{{\rm i}}

\def\rhco{{Rh\textsubscript{1}Co\textsubscript{3}}}
\def\zsm{{Rh\textsubscript{1}Co\textsubscript{3}-ZSM-5}}

\newsavebox{\leftcolbox}

\begin{document}

\title{Probing CO Adsorption on \zsm~Hydroformylation Catalysts\\ using Quantum-Classical Computation} 
\author{Christopher Lamb}
\email{cdl92@physics.rutgers.edu}
\thanks{These authors contributed equally to this work.}
\affiliation{Department of Physics and Astronomy, Rutgers University, Piscataway, NJ 08854-8019, USA}
\author{Tianyou Mou}
\email{tianyou@vt.edu}
\thanks{These authors contributed equally to this work.}
\affiliation{Chemistry Division, Brookhaven National Laboratory, Upton, NY 11973-5000, USA}
\author{Layla Hormozi}
\affiliation{Computing and Data Sciences Directorate, Brookhaven National Laboratory, Upton, NY 11973-5000, USA}
\author{Robert M. Konik}
\affiliation{Division of Condensed Matter Physics and Materials Science,
Brookhaven National Laboratory, Upton, NY 11973-5000, USA}
\author{Ping Liu}
\email{pingliu3@bnl.gov}
\affiliation{Chemistry Division, Brookhaven National Laboratory, Upton, NY 11973-5000, USA}
\author{Ananda Roy}
\email{ananda.roy@physics.rutgers.edu}
\affiliation{Department of Physics and Astronomy, Rutgers University, Piscataway, NJ 08854-8019, USA}

\begin{abstract}
    Design of high-performance catalysts requires accurate modeling of complex catalytic behavior at an atomic level, which remains challenging for traditional classical methods like density functional theory and ab-initio numerical techniques. Hybrid quantum-classical algorithms provide a complementary route for tackling this problem. Here, we present a quantum-classical workflow for the analysis of catalytic processes on current noisy quantum hardware. The workflow is benchmarked by computation of the carbon monoxide (CO) binding energy on \zsm, an effective descriptor to probe the hydroformylation behaviors. This calculation entails consistent basis and energy treatments with balanced active-space selection across the isolated CO, the catalyst, and the combined system. Specifically, density functional theory calculations truncate the realistic {\zsm} catalyst to the \rhco~cluster, which dominantly contributes to the CO binding energy.  Classical wavefunction calculations of the truncated system assess the Gaussian-basis model and evaluate the CO binding with ghost-basis counterpoise corrections. Density-difference analysis and coupled-cluster natural orbitals then guide the construction of reduced Hamiltonians suitable for current quantum hardware.  The resulting Hamiltonians are analyzed using a hybrid quantum-classical algorithm relying on the Euler-Cartan circuit ansatz. The CO binding energy computed on \texttt{ibm\_phoenix} is found to deviate by only 0.24 eV from the classical complete active-space configuration interaction reference for the same reduced Hamiltonians. This workflow connects a realistic catalyst model to a quantum-hardware calculation, providing a framework for tackling more complex catalysis problems that lie beyond the reach of modern-day classical computers. 
\end{abstract}

\maketitle

\section{Introduction}
Hydroformylation converts alkenes (C\textsubscript{n}H\textsubscript{2n}), carbon monoxide (CO), and hydrogen (H\textsubscript{2}) into aldehydes (R-CHO), providing an atom-efficient route to produce valuable chemical intermediates~\cite{LIU20222630, catal10050510}. Conventionally, homogeneous Rh- and Co-based catalysts are highly active and selective, but suffer from difficult homogeneous separation and recycling, ligand degradation and metal leaching, and sensitivity to catalyst poisons and competing side reactions~\cite{franke2012applied}. Zeolites can mitigate some of these challenges by confining atomically dispersed Rh and subnanometer clusters within reproducible microporous environments that act as stable inorganic ligands for easy separation, low metal usage, and selective aldehyde synthesis~\cite{zhang2024regioselective, dou2024regioselective}. Despite these advances, Rh-zeolite catalysts may undergo CO-induced Rh migration and leaching, restricted diffusion of bulky C\textsubscript{n}H\textsubscript{2n}, undesirable Rh deposition at external surface sites,  acid-catalyzed side reactions, and less tunable ligand environments. Addressing these challenges requires an atomic  capture of how catalysts behave under reaction conditions.

Density functional theory~(DFT) is indispensable for optimizing extended catalyst models and establishing mechanistic trends, but its accuracy depends on the exchange-correlation approximation and can become uncertain when localized metal states, near-degenerate orbitals, and adsorbate-induced rehybridization contribute to the same energy difference~\cite{gujarati2023quantum, di2024platinum}. Systematically improvable wavefunction methods can provide an independent hierarchy of correlation treatments, yet their cost rises steeply with the number of electrons and orbitals. 

\begin{figure*}
    \centering
    \includegraphics[width=\textwidth]{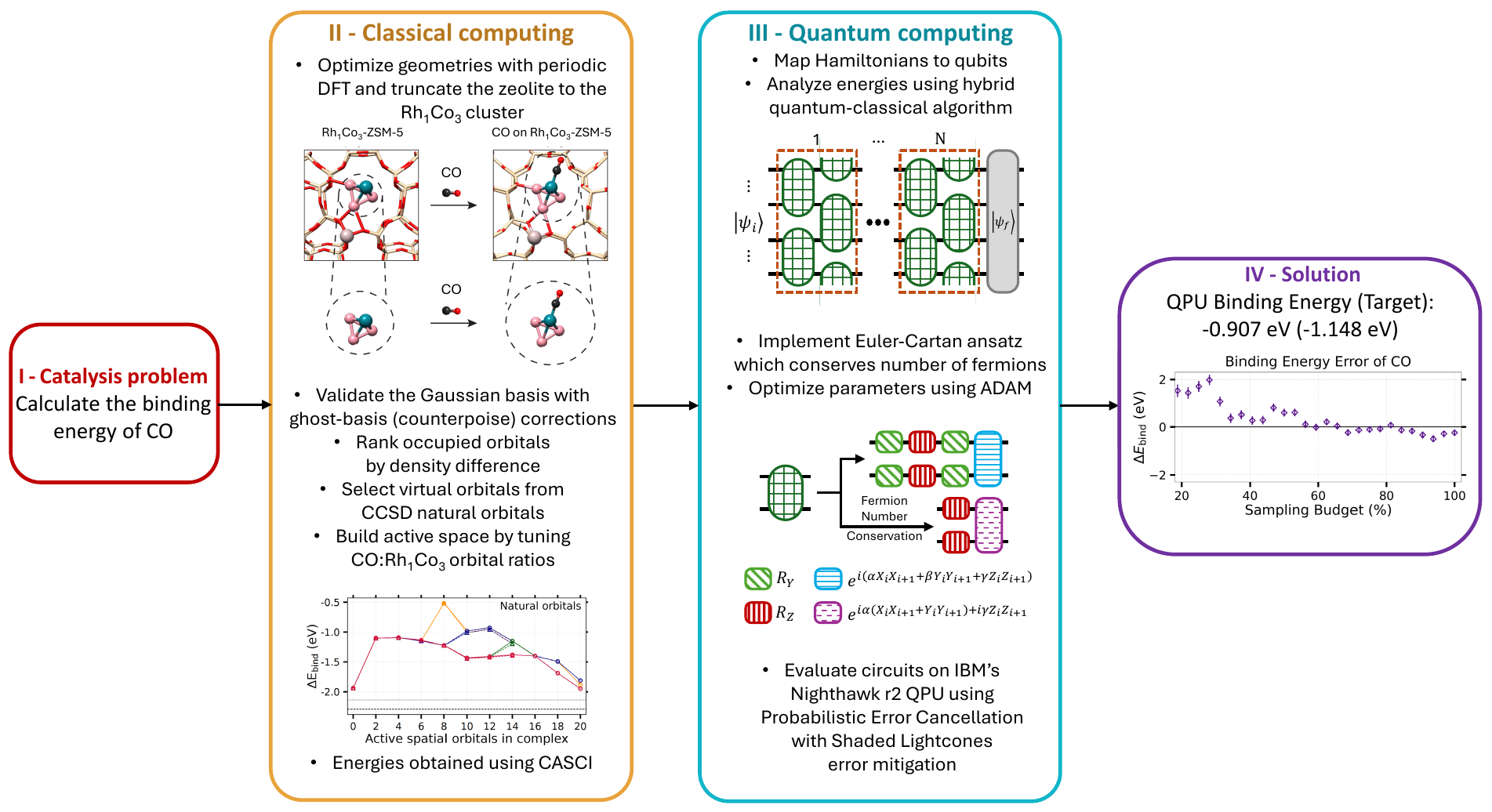}
    \caption{\label{fig:workflow} Workflow from periodic DFT to Gaussian-basis validation, ghost correction, active-space selection, and quantum computation. For a given catalysis problem, relevant Hamiltonians are constructed by appropriate selection of the active space~(see Fig.~\ref{fig:canonical_vs_NO} for more details). In the next step, these fermionic Hamiltonians are mapped to qubit ones. Subsequently, the ground state energies of the latter are computed using a hybrid quantum-classical algorithm relying on the Euler-Cartan circuit ansatz. In this work, the fermion number conserving variant of this ansatz is used. Evaluation of the relevant circuits on noisy quantum hardware, in the presence of appropriate error mitigation techniques, leads to the target solution. In this work, the latter is the binding energy~(see also Fig.~\ref{fig:pec_ibm}).}
\end{figure*}

Quantum algorithms offer a complementary route for treating correlated electronic degrees of freedom. While algorithms such as phase estimation~\cite{Nielsen_Chuang_2000} are the natural candidates for tackling these problems, their implementation on current quantum hardware for problems of practical interest remains challenging. In contrast, hybrid quantum-classical algorithms such as the variational quantum eigensolver~\cite{Peruzzo:2013bzg, Tilly2022, Grimsley2019, Tang2021} are promising candidates for near-term  applications. In this approach, a parametrized quantum circuit is executed on a quantum processor to compute characteristics of eigenstates of Hamiltonians in conjunction with a classical processor. The latter is used to determine the parameters of the quantum circuit being executed and perform necessary post-processing on the data obtained from the quantum hardware.  

However, not all the orbitals of a realistic catalyst model can be represented on a current quantum processor which has a modest number of qubits. As such, the utility of these quantum-classical algorithms relies on efficient embeddings of a compact correlated subsystem within a larger environment treated at a mean-field or perturbative level. In this setting, reducing the Hamiltonian is not merely a technical pre-processing step but crucially determines the bond rearrangements and charge transfers that dominate the catalyst-adsorbate interactions. Following this classical computing step, a suitably-chosen parametrized quantum circuit and an efficient classical optimization scheme are necessary to analyze its properties on a quantum processor. The latter is plagued by detrimental effects of noise. Consequently, shallow-depth circuits, combined with robust schemes of error mitigation, are essential for practical viability of the algorithm. Previous quantum-hardware studies have demonstrated the feasibility of hybrid quantum–classical workflows for the Langmuir-Hinshelwood type of surface chemical steps, which involve bond scission or association of adsorbed surface species~\cite{gujarati2023quantum, di2024platinum, christopoulou2024quantum, ettenhuber2025calculating, robledo2025chemistry}. However, constructing tractable models to capture other types of chemical steps, controlling measurement noise, and obtaining reliable energy differences remain challenging.

Here, we present a hybrid quantum-classical workflow for studying realistic catalytic processes (Fig.~\ref{fig:workflow}). We benchmark the workflow by analyzing the CO adsorption process on {\zsm}~(Panel I), recently reported to catalyze ethylene (C\textsubscript{2}H\textsubscript{4}) hydroformylation with high activity, selectivity, and promising stability \cite{yuan2025controlling}. CO adsorption was found to be a direct probe of hydroformylation behaviors, which should be strong enough to enable formation of active Rh\textsubscript{1}(CO)\textsubscript{2} centers for C\textsubscript{2}H\textsubscript{4} displacement but weak enough to enable CO insertion to the adsorbed *C\textsubscript{2}H\textsubscript{5} intermediate. In addition, calculating the CO binding energy, which corresponds to the energy difference between CO/\zsm~and its separated components, CO and {\zsm}, is more computationally challenging than the calculations reported earlier for surface steps \cite{gujarati2023quantum, di2024platinum, christopoulou2024quantum, ettenhuber2025calculating, robledo2025chemistry}. Instead of one type of system, it requires consistent treatment of two types of chemical systems, nonmetal and metal-based, separately. Translating the periodic catalyst into a finite Gaussian-basis Hamiltonian also requires controlling basis-set superposition error and differences among the three orbital spaces.

The workflow begins with DFT calculations to truncate \zsm~to a \rhco~cluster based on the dominant contribution to CO binding on \zsm~(Panel II, Fig.~\ref{fig:workflow}). Based on the \rhco~cluster, we construct and validate a Gaussian-basis representation, quantify adsorption energies with ghost-basis corrections, and benchmark Hartree-Fock (HF), second-order Møller–Plesset perturbation theory (MP2), and coupled-cluster (CCSD) results using PySCF \cite{Sun2018pyscf, Sun2020pyscf}. To build compact active spaces, we evaluate how the allocation of orbitals between CO and the \rhco~cluster affects the binding energy. 
Specifically, the density-difference (DD) criterion identifies the occupied orbitals involved in adsorption. For the system studied, a balanced selection comprises two CO and six \rhco~occupied orbitals, i.e., eight occupied orbitals in the CO/\rhco~complex. Virtual orbitals are then selected from CCSD natural orbitals (NOs), which converge the binding energy considerably faster than canonical virtual orbitals. The same protocol is applied to construct the reduced Hamiltonians of CO, the \rhco~cluster and the CO/\rhco~complex. Finally, the ground state energy of each constructed Hamiltonian is calculated using complete active-space configuration interaction (CASCI). These energies were used as targets for the quantum computing step of the workflow.

The classically-computed fermionic Hamiltonians are mapped to those governing qubits using the Jordan-Wigner transformation using the OpenFermion-PySCF package~\cite{mcclean2019openfermionelectronicstructurepackage}. With this transformation of the fermionic Hamiltonians to Pauli operators, we can append these observable Pauli measurements to the quantum circuits and evaluate the ground state energies. These energies are then analyzed using a hybrid quantum-classical algorithm (Panel III, Fig.~\ref{fig:workflow}). To that end, we use the Euler-Cartan circuit ansatz~\cite{Roy2024ec, Rogerson2024, Roy:2024xdi} that explicitly conserves the U(1) symmetry corresponding to the number of fermions in the system. The parameters of the circuit are obtained using the ADAM optimization method~\cite{Kingma2017}. Subsequently, the energy is computed by evaluating the obtained circuit on noisy quantum hardware in the presence of error mitigation techniques. This led to the final binding energy (Panel IV of Fig.~\ref{fig:workflow}).

Compared with earlier studies of surface reactions \cite{gujarati2023quantum, di2024platinum, christopoulou2024quantum, ettenhuber2025calculating, robledo2025chemistry}, the current workflow examines how orbitals should be balanced between completely different chemical systems, CO and a~\rhco~cluster, then uses classically optimized, particle-number-conserving circuits and error mitigation to measure the three energies on an IBM processor. The calculations with QPU result in a binding energy that differs from the CASCI value by only 0.24 eV. This is comparable to what has been  previously reported for surface steps over  transition metal systems ($\approx 0.30$ eV) as presented in Refs.~\cite{di2024platinum, christopoulou2024quantum}. The work demonstrates a hardware-tested approach to evaluate a catalytically relevant adsorption process and binding energy, paving the way towards tackling realistic catalysis problems.

\section{Results and Discussion}
\subsection{Classical pre-processing}
Following the general hybrid strategy used in Ref.~\cite{gujarati2023quantum} for surface reactions, the pre-processing starts with geometry optimization of {\zsm} that is experimentally synthesized, as well as CO and CO/\zsm~using classical methods. The structures of all three systems were optimized using plane-wave DFT with periodic boundary conditions (computational details in Methods, Sec.~\ref{sec:chem_methods}). Here, CO is adsorbed at the Rh site of {\zsm}, whose \rhco~active site was identified experimentally~\cite{yuan2025controlling}. 

In the classical pre-processing, each system, particularly {\zsm} and CO/{\zsm}, was first described with periodic DFT to establish a chemically realistic geometry and environment, after which the adsorption region is translated into a localized Hamiltonian suitable for correlated-wavefunction and quantum computing calculations~\cite{gujarati2023quantum}. Specifically, the CO adsorption process is represented by
\begin{equation}\label{eq:1}
    \text{CO + \zsm \ $\rightarrow$ CO/\zsm}
\end{equation}
and the binding energy of CO is defined by 
\begin{equation}\label{eq:2}
    \Delta E_{\text{\rm bind}} = E_{\text{CO/\zsm}} - E_{\text{\zsm}} - E_{\text{CO}}.
\end{equation}
Here, $E$ represents the DFT-calculated total energies of CO/\zsm, \zsm, and CO, respectively. The results show strong CO binding at the atop Rh site, with $\Delta E_{\rm bind} = -2.24$~eV (Table~\ref{tab:co_details}). The optimized structures and their atomic coordinates are given in Methods. Here, the same geometries, electronic states, basis specifications, and numerical thresholds were used for all types of calculations of the three systems, ensuring that changes in the binding energy are attributed to the electronic-structure method or active-space selection rather than to inconsistent pre-processing.

This is followed by truncating the atoms, and subsequently the orbitals, of the realistic \zsm~catalyst, which is too large to be analyzed on current quantum processors, while maintaining catalytic relevance and reasonable accuracy for the CO binding energy of the resulting truncated model (Fig.~\ref{fig:workflow}, Panel II). According to the DFT-optimized structure of CO/\zsm, there is no direct interaction of the active Rh center or the adsorbed CO with ZSM-5. Therefore, we hypothesize that the contribution of ZSM-5 to the CO binding energy is subtle. Indeed, the DFT calculations show that on removing ZSM-5, the CO binding on the \rhco~cluster is shifted by only 0.06~eV ($\Delta E_{\rm bind} = -2.30$~eV, Table~\ref{tab:co_details}).

\begin{table}
\renewcommand{\arraystretch}{1.2}
\begin{ruledtabular}
\begin{tabular}{cccc}
System & \makecell{Basis\\representation} & \makecell{Counterpoise\\correction} & $\Delta E_{\rm{bind}}(\rm{eV})$ \\
\hline
\makecell{Full\\\zsm} & Plane-wave & No  & $-2.241$ \\
\makecell{\rhco\\cluster} & Plane-wave & No  & $-2.300$ \\
\makecell{\rhco\\cluster} & Gaussian   & No  & $-2.470$ \\
\makecell{\rhco\\cluster} & Gaussian   & Yes & $-2.299$ \\
\end{tabular}
\end{ruledtabular}
\caption{\label{tab:co_details}Effects of structural truncation, basis
representation, and counterpoise correction on the CO binding energy.}
\end{table}

\begin{figure*}
    \centering
    \begin{minipage}[b]{\textwidth}
        \begin{tikzpicture}
            \node[anchor=south west, inner sep=0] (imageA) at (0,0) {\includegraphics[width=\textwidth]{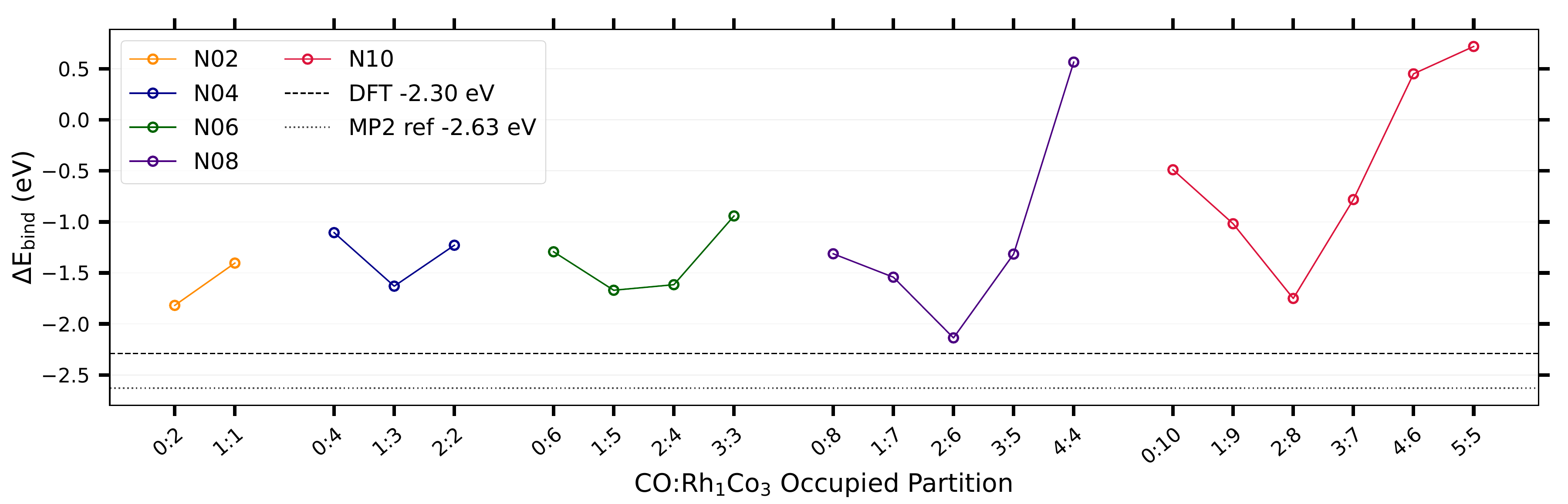}};
            \node[anchor=north west, fill=white, fill opacity=0.8, text opacity=1, inner sep=3pt, xshift=-1pt, yshift=8pt] at (imageA.north west) {\textbf{(a)}};
        \end{tikzpicture}
    \end{minipage}
    
    \vspace{-1.em}
    
    \begin{minipage}[b]{\textwidth}
        \begin{tikzpicture}
            \node[anchor=south west, inner sep=0] (imageB) at (0,0) {\includegraphics[width=\textwidth]{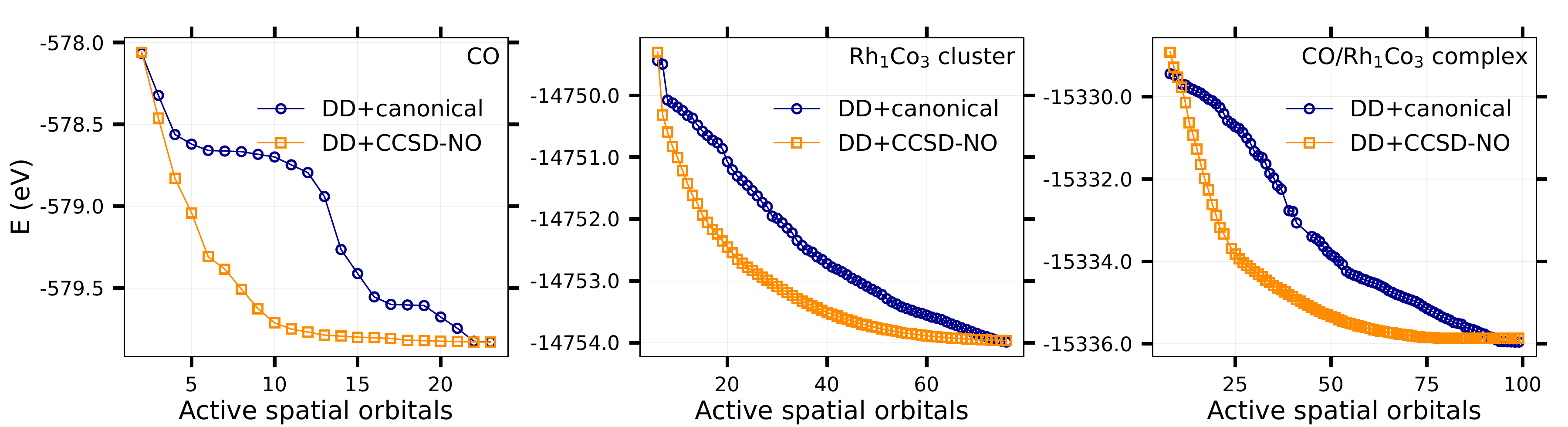}};
            \node[anchor=north west, fill=white, fill opacity=0.8, text opacity=1, inner sep=3pt, xshift=-1pt, yshift=8pt] at (imageB.north west) {\textbf{(b)}};
        \end{tikzpicture}
    \end{minipage}
    
    \vspace{0.5em}
    
    \begin{minipage}[b]{\textwidth}
        \begin{tikzpicture}
            \node[anchor=south west, inner sep=0] (imageC) at (0,0) {\includegraphics[width=\textwidth]{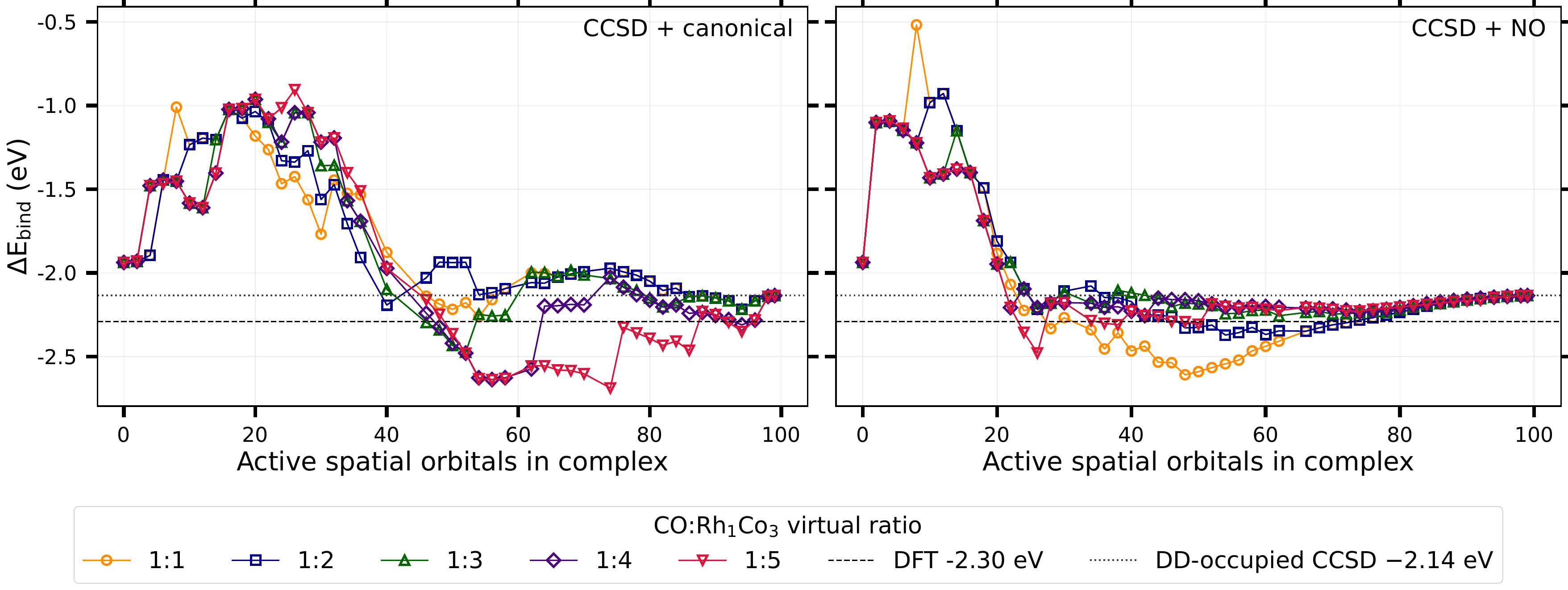}};
            \node[anchor=north west, fill=white, fill opacity=0.8, text opacity=1, inner sep=3pt, xshift=-1pt, yshift=8pt] at (imageC.north west) {\textbf{(c)}};
        \end{tikzpicture}
    \end{minipage}
    \caption{(a) CO binding energy for different CO:\rhco~partitions of the occupied DD template at total occupied sizes N02--N10; the dashed and dotted lines mark the periodic DFT ($-2.30$~eV) and full MP2 ($-2.63$~eV) references. (b) CCSD total-energy convergence of CO, the \rhco~cluster and the CO/\rhco~complex using canonical virtual orbitals or CCSD natural orbitals for the N08/CO2:Rh6 occupied selection. (c) CO binding energy as a function of the total number of active orbitals for CO:\rhco~virtual-orbital ratios from 1:1 to 1:5. The N08/CO2:Rh6 DD occupied space is fixed and the virtual orbitals are either canonical orbitals or CCSD NOs. The dashed and dotted lines show the periodic DFT ($-2.30$~eV) and DD-occupied CCSD ($-2.14$~eV; eight DD occupied orbitals and all virtual orbitals) reference binding energies, respectively.}
    \label{fig:orbital_plots}
\end{figure*}
Based on the optimized CO, \rhco~cluster and CO/\rhco~complex structures, molecular Hamiltonians were constructed and evaluated in PySCF using localized Gaussian basis functions (computational details in Methods, Sec.~\ref{sec:chem_methods}). However, $\Delta E_{\rm bind}$ becomes $-2.47$~eV, corresponding to a 0.17~eV offset from the plane-wave value (Table~\ref{tab:co_details}). This is because the change in representation introduces basis-set superposition error (BSSE): in the CO/\rhco~complex, each fragment can borrow basis functions centered on the other fragment, thereby appearing artificially stabilized. We correct this imbalance with ghost-basis (counterpoise) calculations, evaluating each fragment in the full basis of the CO/\rhco~complex. If A denotes CO, B the \rhco~cluster, and AB the CO/\rhco~complex, the counterpoise-corrected binding energy is expressed as 
\begin{equation}\label{eq:3}
    \Delta E_{\rm bind}^{\rm CP} = E_{\rm AB}^{\rm AB} - E_{\rm B}^{\rm AB} - E_{\rm A}^{\rm AB},
\end{equation}
where the superscript denotes the basis in which each energy is evaluated. With this correction, $\Delta E_{\rm bind}^{\rm CP} = -2.30$~eV, reproducing the plane-wave value for the \rhco~cluster (Table~\ref{tab:co_details}). This computational setup is validated and used as the finite representation for the subsequent calculations described below, including HF to provide the mean-field baseline, MP2 and CCSD to quantify the effects of correlation on the binding energy, and CASCI to supply an exact classical solution within each selected active space.

\begin{figure*}
    \centering
    \begin{minipage}[b]{0.98\textwidth}
        \begin{tikzpicture}
            \node[anchor=south west, inner sep=0] (imageA) at (0,0) {\includegraphics[width=\textwidth]{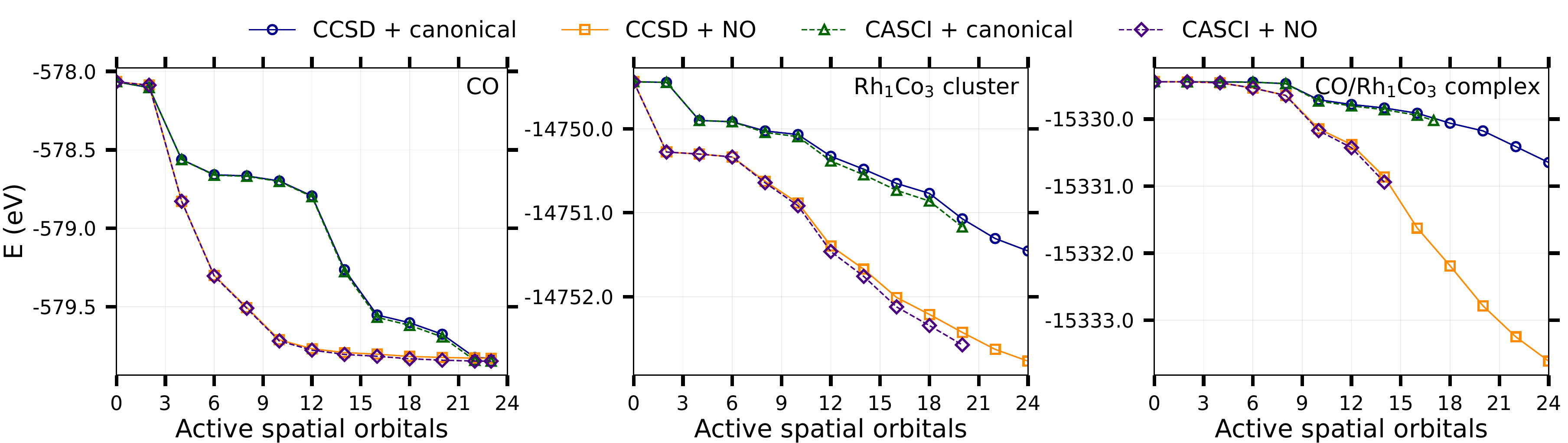}};
            \node[anchor=north west, fill=white, fill opacity=0.8, text opacity=1, inner sep=3pt, xshift=-1pt, yshift=8pt] at (imageA.north west) {\textbf{(a)}};
        \end{tikzpicture}
    \end{minipage}
    
    \vspace{0em}
    
    \begin{minipage}[b]{\textwidth}
        \begin{tikzpicture}
            \node[anchor=south west, inner sep=0] (imageB) at (0,0) {\includegraphics[width=\textwidth]{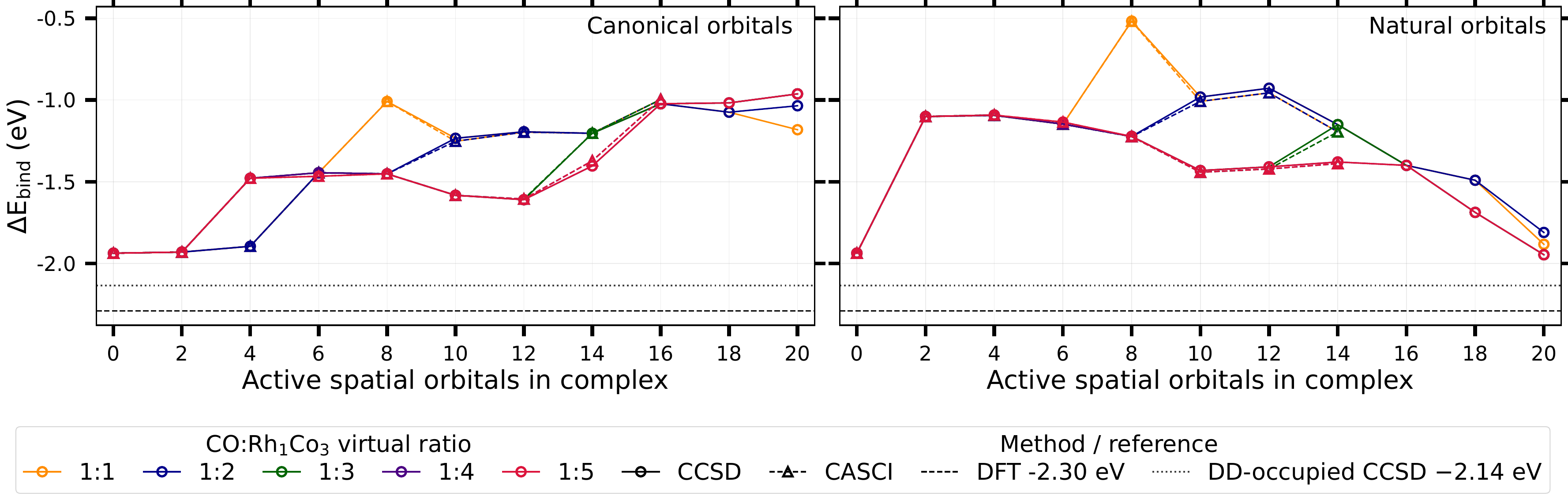}};
            \node[anchor=north west, fill=white, fill opacity=0.8, text opacity=1, inner sep=3pt, xshift=-1pt, yshift=8pt] at (imageB.north west) {\textbf{(b)}};
        \end{tikzpicture}
    \end{minipage}
    \caption{(a) Total energies of CO, the \rhco~cluster, and the CO/\rhco~complex as functions of the number of active spatial orbitals, comparing CCSD and CASCI in canonical and CCSD natural-orbital representations. (b) CO binding energies calculated from the corresponding component energies for CO:\rhco~virtual-orbital ratios from 1:1 to 1:5, shown separately for canonical and natural orbitals. Solid lines with circles denote CCSD and dashed lines with triangles denote CASCI. Horizontal lines mark the periodic DFT ($-2.30$~eV) and DD-occupied CCSD ($-2.14$~eV) reference binding energies.}
    \label{fig:canonical_vs_NO}
\end{figure*}
\subsection{Active-Space Construction}
The active space is constructed in two stages to independently control the orbitals describing CO and the \rhco~cluster. Occupied orbitals were ranked with the density-difference (DD) criterion, which emphasizes orbitals participating in the electronic redistribution induced by CO adsorption. The virtual sector was then ordered using CCSD natural orbitals (NOs). Applying the same selection protocol to the CO/\rhco~complex, CO and the \rhco~cluster ensures that the calculated binding energy depends on active-space size and composition rather than inconsistent orbital definitions. Details of the orbital selection and the balanced-growth procedure are given in Methods, Sec.~\ref{sec:chem_methods}.

The occupied-space test includes variations in both the total number of occupied template orbitals and their partition between CO and the \rhco~cluster (Fig.~\ref{fig:orbital_plots}a). The labels N02, N04, N06, N08, and N10 denote total occupied-template sizes of 2, 4, 6, 8, and 10 orbitals, respectively. For each scenario, all possible partitions were evaluated (Fig.~\ref{fig:orbital_plots}a). For example, the N06 series includes CO:\rhco~partitions of 0:6, 1:5, 2:4, and 3:3. A new active space was generated for each partition, and the CO binding energy was recomputed, with the periodic DFT value ($-2.30$~eV) and the full MP2 value ($-2.63$~eV) retained as references. This scan therefore tests the balance of the two fragments in addition to the nominal active-space size.

The results show that increasing the occupied-space size alone does not guarantee systematic convergence (Fig.~\ref{fig:orbital_plots}a). CO-free partitions consistently give binding energies that are too weak, confirming that occupied adsorbate orbitals must be represented explicitly. Adding one or two CO-centered orbitals generally strengthens the interaction, but more balanced partitions at the larger N08--N10 sizes can become strongly nonmonotonic and, in several cases, even predict positive binding energies that are unrealistic. The N08/CO2:Rh6 partition (two CO occupied orbitals and six~\rhco~occupied orbitals) was selected as the working occupied space for the subsequent virtual-orbital tests, as it gives the closest agreement with the DFT reference (Fig.~\ref{fig:orbital_plots}a).

With the N08/CO2:Rh6 occupied selection fixed, canonical and natural virtual orbitals were first compared for the CO/\rhco~complex, CO, and the \rhco~cluster (Fig.~\ref{fig:orbital_plots}b). The canonical sequences (DD + canonical) exhibit several step-like changes as the active space grows, whereas the CCSD-NO (DD + CCSD-NO) sequences reduce the component energies more smoothly and reach their plateaus with fewer orbitals. The canonical and NO bases were then used for the virtual-space ratio scan in Fig.~\ref{fig:orbital_plots}c. During this scan, the number of CO virtual orbitals was coupled to the number of~\rhco~virtual orbitals through fixed ratios from 1:1 to 1:5, and the total active space was enlarged while preserving each ratio. There is a significant difference in the convergence rate, where the canonical orbitals show obvious fluctuations and hardly converge, while for the NOs, all ratios approach the converged value within about 22 active orbitals, with relatively small fluctuations thereafter. Among the NO series, the 1:4 ratio outperforms the others, featuring fast convergence with relatively small fluctuations.

\subsection{CASCI Calculation}
After the occupied density-difference orbitals and the CCSD-NOs were selected, the remaining orbitals were frozen and the electronic Hamiltonian was projected into the reduced orbital space. The projected Hamiltonian was then diagonalized using the CASCI method in the complete determinant basis allowed by the selected numbers of active electrons and active orbitals. Separate calculations were performed for the CO/\rhco~complex, the \rhco~cluster, and CO using the same Gaussian basis as in the classical pre-processing, with each fragment evaluated using the ghost-basis corrections. Inactive and unselected occupied orbitals were held at their reference occupations, while excluded virtual orbitals remained empty, and the resulting mean-field contributions were incorporated into the scalar and one-electron terms of the active-space Hamiltonian. The total energies of CO, the \rhco~cluster, and the CO/\rhco~complex using canonical orbitals and CCSD-NO are shown in Fig.~\ref{fig:canonical_vs_NO}a. For a given orbital representation and active space, the CASCI and CCSD traces nearly overlap for all three components, showing that the two methods predict closely consistent energies within the same truncated orbital space. 

The CO binding energy was calculated by following Eq.~\eqref{eq:3} with counterpoise correction. With this convention, the CO binding energies with CO:\rhco~virtual-orbital ratios from 1:1 to 1:5 in both canonical orbital and CCSD-NO spaces were calculated (Fig.~\ref{fig:canonical_vs_NO}b). The binding energy differences between the CASCI and CCSD methods remain small, even though both methods still require more orbitals to meet the convergence criteria, as shown in Fig.~\ref{fig:canonical_vs_NO}. For all three components using the CCSD-NO method, the CASCI one- and two-electron integrals were mapped to a qubit Hamiltonian without modification. In this way,  a reduced active‑space Hamiltonian is created by projecting the full Hamiltonian onto the active subset for the quantum processor. Furthermore, the CASCI ground state energy was used as the benchmark target for the quantum-computed energy. 

\subsection{Quantum Simulation}
\begin{table}
\begingroup
\setlength{\tabcolsep}{2pt}
\begin{ruledtabular}
\begin{tabular}{@{}lccc@{}}
Details & CO & \makecell{\rhco\\cluster} & \makecell{CO/\rhco\\complex}\\
\hline
Qubits ($L$)              & 4     & 8     & 12 \\
Layers ($N$)              & 4     & 4     & 9 \\
Hamiltonian terms         & 15    & 361   & 1,819 \\
Pauli grouped bases       & 5     & 100   & 499 \\
Randomizations ($K$)      & 4,096 & 8,192 & \mbox{8,192--16,384} \\
Shots per randomization ($S$)        & 64    & 64    & 64 \\
Shaded Lightcone bias                  & 0.5\% & 0.5\% & 0.5\% \\
\end{tabular}
\end{ruledtabular}
\endgroup
\caption{Details for the quantum circuit execution. The table shows the number of qubits (L) and unitary layers (N) used in the circuits to gather the data for each system. We also include the number of terms when the Hamiltonian was converted to Pauli string observables and then the number of combined Pauli bases by grouping commuting Pauli terms together. Finally, the details for the Probabilistic Error Cancellation with Shaded Lightcones including the number of randomizations ($K$), shots per randomization ($S$), and the shaded bias at the edge of the lightcone are given.}
\label{tab:qc_details}
\end{table}

The quantum computing step  analyzes the reduced Hamiltonian obtained from its classical counterpart with a quantum-classical algorithm. This is done by mapping the problem to that of qubits using the  OpenFermion-PySCF package~\cite{mcclean2019openfermionelectronicstructurepackage}. Subsequently, ground state energies of the corresponding spin Hamiltonians are obtained using a variational quantum algorithm~\cite{Peruzzo:2013bzg, Tilly2022}. To that end, a parametrized quantum circuit is applied on an initial state,~$|\psi_i\rangle$, which is chosen to be the Hartree-Fock state~(see Panel III of Fig.~\ref{fig:workflow}). The purpose of the applied circuit is to implement a unitary operator that rotates the initial state to one that is a good approximation of the ground state of the Hamiltonian under consideration. This unitary operator is parametrized by~$N$ structurally-similar, but mutually-distinct layers. Each of these~$N$ layers is built out of even and odd sublayers of nearest-neighbor SU(4) unitary operators. The latter are parametrized using Euler and Cartan's decomposition of single and two qubit operators~\cite{Roy2024ec, Roy:2024xdi}. Notice that~$Z_{\rm tot} = \sum_i Z_i$ is a symmetry of the molecular Hamiltonian arising from the conservation of the fermion number. We found that starting with the Hartree-Fock state and choosing the Euler-Cartan ansatz while conserving the fermion number led to faster-converging circuits with shallower depths when compared to choosing the full ansatz. In the symmetry-conserving variant, the compressed SU(4) unitary operator acting on~$i, i+1$ sites (rounded box in Fig.~\ref{fig:workflow}) is decomposed to a restricted SU(4) entangler:~${\rm exp}[\ri\alpha(X_iX_{i+1} + Y_iY_{i+1}) + \ri\gamma Z_iZ_{i+1}]$ and two~$R_z$ rotations. Finally, the number of layers is systematically increased until the desired precision is achieved.
\begin{figure*}
    \centering
    \begin{minipage}[t]{0.3\textwidth}
        \begin{tikzpicture}[baseline=(imageA.north)]
            \node[anchor=south west, inner sep=0] (imageA) at (0,0) {\includegraphics[width=\textwidth]{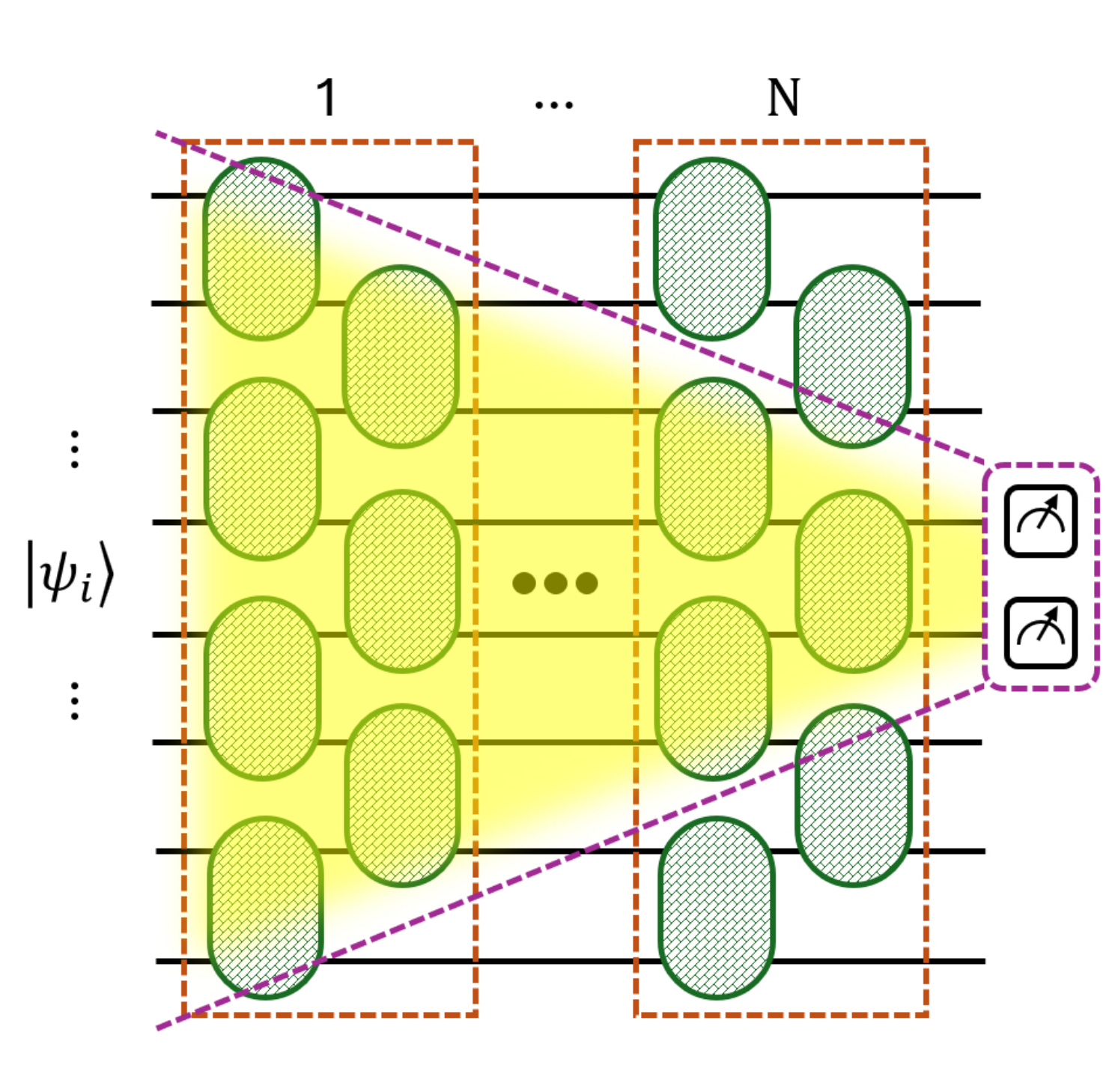}};
            \node[overlay, anchor=north west, fill=white, fill opacity=0.8, text opacity=1, inner sep=3pt, xshift=-15pt, yshift=-2pt] at (imageA.north west) {\textbf{(a)}};
        \end{tikzpicture}
    \end{minipage}
    \hfill%
    \begin{minipage}[t]{0.65\textwidth}
        \begin{tikzpicture}[baseline=(imageB.north)]
            \node[anchor=south west, inner sep=0] (imageB) at (0,0) {\includegraphics[width=\textwidth]{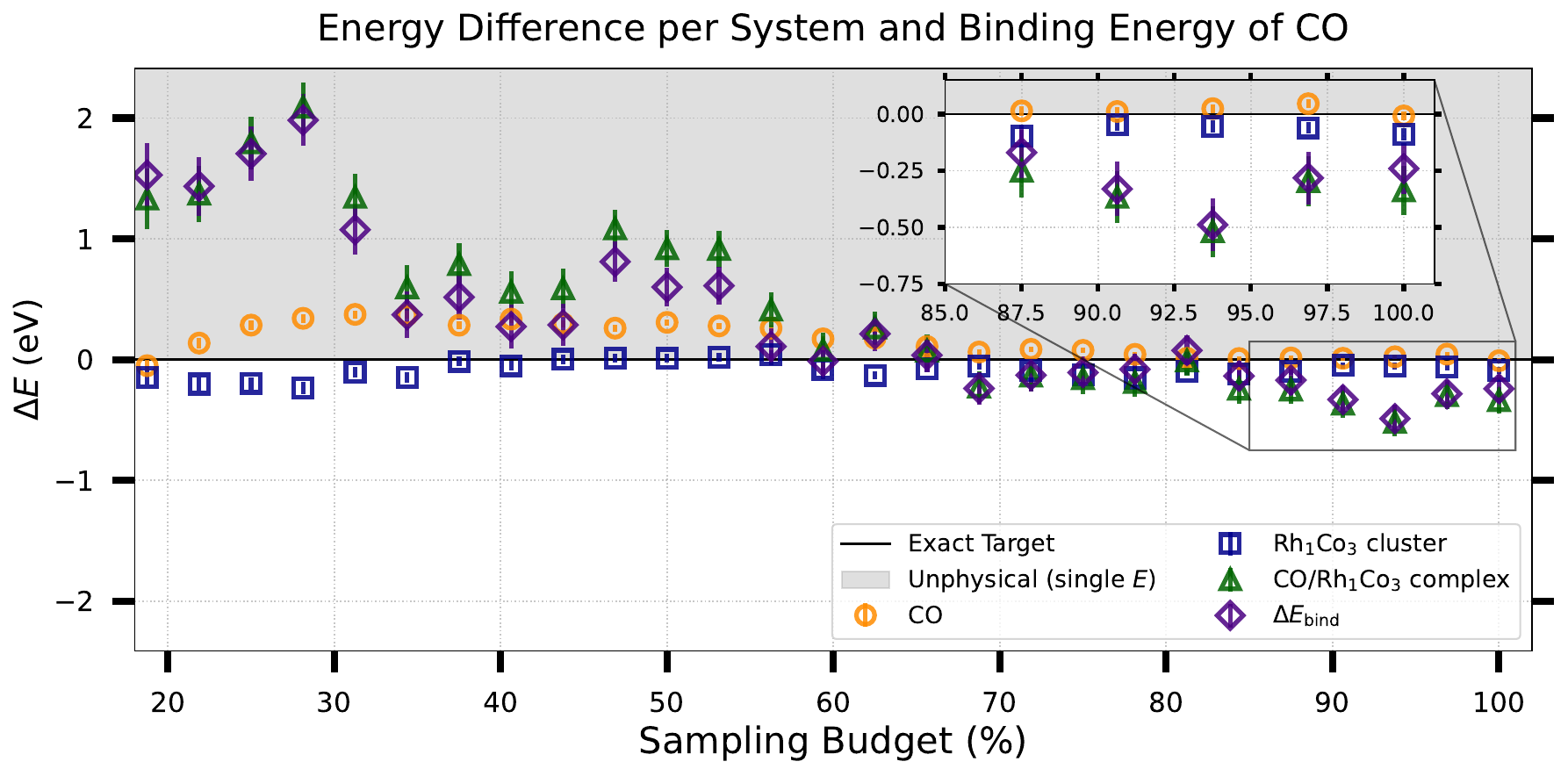}};
            \node[overlay, anchor=north west, fill=white, fill opacity=0.8, text opacity=1, inner sep=3pt, xshift=-15pt, yshift=-2pt] at (imageB.north west) {\textbf{(b)}};
        \end{tikzpicture}
    \end{minipage}
    \caption{\label{fig:pec_ibm}(a) Schematic of the quantum circuit showing the Probabilistic Error Cancellation with Shaded Lightcones. The gradient at the boundary of the lightcone represents the introduced bias by shading the lightcone. Note that the color gradient is exaggerated in the image to illustrate the concept. A bias of 0.5\% was chosen for  the collected data. (b) Data collected from $\texttt{ibm\_phoenix}$. The y-axis shows the error in the energy,~$\Delta E$, obtained by taking the difference of the results from the quantum hardware from that obtained using CASCI method. The x-axis shows the fraction of the sampling budget. The latter equals the number of PEC randomizations for the different systems. The sampling budget for CO, the \rhco~cluster, and the CO/\rhco~complex was 4,096, 8,192, and 8,192--16,384, respectively, and was chosen based on the noise model. Each of the randomizations had 64 shots. The sampling budget for the CO/\rhco~complex varied as the number of circuits was batched into smaller jobs and executed over multiple days. This was done to reduce the execution time of the jobs and reduce drifts in the noise model. The final resulting energy expectation values are shown in Table~\ref{tab:data_details}. More details for the quantum circuits are given in Table~\ref{tab:qc_details}.}
\end{figure*}
For a qubit system of length~$L$ and~$N$ layers, the total number of unknown parameters equals~$[L + (2\times L/2) + L + 2\times(L/2 - 1)]N = (4L - 2)N$, where the SU(4) operator connecting the first and the last qubit is omitted for ease of implementation of noiseless simulations. The task of the optimization problem is to find the values for these parameters. This is performed following the circuit optimization framework developed in Ref.~\cite{Roy:2024xdi}. For the noiseless simulations, the relevant time evolution is implemented using the time-evolved block-decimation technique~\cite{Vidal2004tebd} with the qubit wavefunctions represented as matrix product states. The parameters were determined using the ADAM optimization method~\cite{Kingma2017} implemented using PyTorch's reverse-mode automatic differentiation framework~\cite{Paszke2019}. Following Ref.~\cite{Roy:2024xdi}, a Lorentzian broadening is used to avoid divergences associated with near-degenerate singular values~\cite{Liao2019}. The associated broadening parameter was set to~$10^{-12}$. Furthermore, the presence of complex matrices requires the inclusion of an extra term~\cite{wan2019automaticdifferentiationcomplexvalued} in the computation of the gradient used in backpropagation during the SVD truncation step. This is in addition to the usual ones discussed in Refs.~\cite{Townsend2016, seeger2019autodifferentiatinglinearalgebra}.

The initial angles for all the parameters were chosen to be~$\theta_0 = 0.1$. While increasing the number of layers from~$N$ to~$N + 1$, the results from the optimization of the~$N$ layers were used alongside an additional layer with angles~$\theta_0/k$. Here,~$k$ was chosen to be 10 for CO and the \rhco~cluster. The same parameter was chosen to be 100 for the CO/\rhco~complex to improve convergence. The initial learning rate for the ADAM optimizer was set to be 0.02 with it decaying by a factor of 2 after every 100 iterations until a minimum learning rate of 0.005 was reached. Due to the limited amount of time allocated on the quantum processing unit~(QPU), the parameters of the circuit were obtained using the classical technique described above. The obtained circuit parameters were then used to evaluate the circuit on the QPU and compute the ground state energy. The convergence of the noiseless circuit optimization with the number of layers is shown in Table~\ref{tab:noiseless_energies} within Sec.~\ref{sec:methods_qc} of Methods. 

\begin{table*}
\begin{ruledtabular}
\begin{tabular}{cccccc}
Energy (eV) & CO & \makecell{\rhco\\cluster} & \makecell{CO/\rhco\\complex} & $\Delta E_{\rm bind}$ & Error in $\Delta E_{\rm bind}$\\
\hline
CASCI Target  & -578.08791 & -14750.30133 & -15329.53710 & -1.14786 &   \\
Hartree-Fock State & -578.06599 & -14749.44025 & -15329.44379 & -1.93755 & 0.78969 \\
Noiseless Simulation & -578.08791 & -14750.28377 & -15329.53426 & -1.16258 & 0.01472 \\
IBM Quantum Data & -578.07950 & -14750.21198 & -15329.19848 & -0.90700 & -0.24086 \\
\end{tabular}
\end{ruledtabular}
\caption{\label{tab:data_details} Comparison of the data collected from the IBM Nighthawk r2 processor, $\texttt{ibm\_phoenix}$ for CO, the \rhco~cluster, and the CO/\rhco~complex with the CASCI target ground state energy as well as those from the noiseless simulation and the Hartree-Fock state. The binding energy, defined in Eq.~\eqref{eq:3}, is calculated for each case. The error in the binding energy is calculated by taking the difference of results obtained using the different methods with that from the CASCI computations. }
\end{table*}

For execution on the QPU, the minimum number of layers for each molecular Hamiltonian was chosen balancing the sampling overhead needed to mitigate the circuits, error relative to the CASCI target energy and available QPU time. The quantum circuits were constructed using Qiskit~\cite{qiskit2024} with the qubit arguments reversed to account for endian formatting differences between the noiseless simulations and the executable circuits. To measure the ground state energy for each system, the Hamiltonians were converted to Pauli string observables. The observables were combined by grouping commuting Paulis to reduce the number of circuits that needed to be run on the QPU. This was done using the built-in functions from the \texttt{qiskit\_addon\_utils} package~\cite{qiskit-addon-utils}. The compiled circuits were then mapped to a qubit-layout that was chosen based on the highest estimated fidelity in the presence of noise before any mitigation. 

To mitigate the noise when collecting data, we implemented Probabilistic Error Cancellation (PEC) with Shaded Lightcones (SLC) and Twirled Readout Error eXtinction (TREX) methods available through Qiskit~\cite{van_den_Berg_2023, tran2023localityerrormitigationquantum, eddins2024lightconeshadingclassicallyaccelerated, qiskit-mitigation, vandenberg2022trex}. The circuits were boxed to identify unique two-qubit gate connections and the noise injection sites for PEC + SLC and TREX. The unique two-qubit gate connections were extracted and a noise learning job was submitted to the QPU to build a noise model. The initial lightcone bounds were estimated for each of the individual observables before the noise learning job was sent and with the resulting noise model the lightcone bounds were updated with the latest data. To avoid sampling to mitigate all the noise in the lightcone, a shading is added at the boundary which introduces a small bias into the results. We selected a 0.5\% bias threshold for the shaded edges. With the lightcones calculated for each observable, the sampling cost was estimated. 

Using the Qiskit primitive Executor in conjunction with Samplomatic~\cite{samplomatic}, a program was compiled to be submitted to the IBM Nighthawk r2 processor, \texttt{ibm\_phoenix}. The Hamiltonians evaluated using the QPU correspond to the NO active spaces CAS(2e,2o) for CO, CAS(4e,4o) for the \rhco~cluster, and CAS(6e,6o) for the CO/\rhco~complex, i.e., 4, 8, and 12 qubits (Table~\ref{tab:qc_details}). These active spaces are much smaller than those required to converge the binding energy (Figs.~\ref{fig:orbital_plots} and~\ref{fig:canonical_vs_NO}), but were chosen based on available resources. Consequently, the CASCI target binding energy for this set of Hamiltonians ($\approx -1.148$~eV, Table~\ref{tab:data_details}) differs from the converged classical value, and the hardware calculation benchmarks the quantum step against this target. Each system had a different sampling budget for the number of randomizations to be submitted for the PEC method. The number of randomizations, $K$, for CO, the \rhco~cluster, and the CO/\rhco~complex were 4,096, 8,192, and 8,192-16,384, respectively, with 64 shots, $S$, per randomization. The number of randomizations for the CO/\rhco~complex varied as the jobs were split over multiple days to keep the job sizes smaller, thereby preventing drifts in the noise model. The resulting energy expectation values are shown in Table~\ref{tab:data_details}. 

The energy convergence as a function of the sampling budget is shown in Fig.~\ref{fig:pec_ibm}. The resulting binding energy (Eq.~\eqref{eq:3}) is shown in Fig.~\ref{fig:pec_ibm} and Table~\ref{tab:data_details}. The errors in the ground state energies obtained for the three molecular Hamiltonians from the quantum hardware when compared to the CASCI target values are less than 0.5 eV. For reference, the same error for the noiseless simulations is of the order of~$10^{-2}$ eV~(see Methods, Table~\ref{tab:noiseless_energies}). The error in the CO binding energy is decreased to $\approx0.24$ eV due to partial cancellation of the errors in the energies of the different molecular Hamiltonians. This is of similar accuracy as what has been reported for surface chemical steps over transition metal systems ($\approx 0.30$ eV) \cite{di2024platinum, christopoulou2024quantum}. Our result demonstrates a quantum-hardware estimate of a catalytically relevant adsorption process via a systematically reduced model, while leaving substantial room to improve quantitative accuracy. 

One possible route would be to generalize the current workflow to a fault-tolerant architecture. Such an implementation would become relevant for analysis of more complex catalytic processes that lie beyond the reach of the near-term hardware. To that end, we analyzed the associated cost of a fault-tolerant implementation of Euler-Cartan circuits. The detailed estimates for a single execution of an~$L = 10^3, N = 10^3$ circuit, corresponding to about 500 orbitals, are provided in Methods, Sec.~\ref{sec:FT_methods}. While clearly beyond the reach of existing quantum devices, such a circuit could be combined with traditional techniques such as phase estimation~\cite{Nielsen_Chuang_2000} to address vastly more complex problems. In the nearer term, a natural way to analyze larger molecules with improved precision would be to implement Sample-based Quantum Diagonalization with quantum error mitigation and detection techniques, enabling larger active spaces, potentially extending calculations beyond the reach of exact classical computations~\cite{robledo2025chemistry, 10.1021/acs.jctc.6c00401, 10.1021/acs.jctc.5c01407, shajan2025toward}.

\section{Conclusion}
To summarize, here we developed a hybrid quantum-classical workflow specifically to describe  adsorption steps that are involved in catalytic processes. The workflow is benchmarked by computing the binding energy of CO on a {\zsm} catalyst, a key descriptor to probe hydroformylation behaviors.  Classical computing truncates the periodic catalyst to its active center,  the \rhco~cluster.  We then validate a Gaussian-basis representation, correct adsorption energies using ghost-basis calculations, and benchmark correlated wavefunction methods. DD + CCSD-NO analysis guides the selection of compact active spaces, including a balanced representation of CO- and \rhco-derived orbitals involved in the adsorption step. The resulting active spaces enable reduction of the full Hamiltonian to a size suitable for quantum algorithms, while maintaining accuracy for CO binding energy. 

The quantum processor analyzes this reduced Hamiltonian, where the ground state energies of the fermionic Hamiltonians required for computing the CO binding energy are obtained using a variational quantum algorithm relying on the universal Euler-Cartan circuit ansatz. In contrast to alternative variants of the variational quantum eigensolver, here a particle-number conserving variant of the universal circuit ansatz is used. An efficient matrix product state based framework is used to perform the noiseless circuit optimization simulations. For implementation on quantum hardware, probabilistic error cancellation, combined with shaded lightcones method, was found to be ideal for mitigating the detrimental effects of noise affecting the quantum processor, which closely captures the CO binding energy obtained using CASCI with deviation of as low as $\approx 0.24$ eV. This demonstrates a quantum-hardware calculation of a catalytically relevant energy. 

The developed workflow extends quantum-hardware calculations from surface reaction steps to adsorption steps. It can be generalized straightforwardly to tackle a wider class of chemistry problems. Potential future directions include extension to analysis of larger active centers as well as  other elementary hydroformylation steps, including ethylene adsorption, CO insertion, and hydrogenation. Given the rapid pace of progress in the improvement of quantum hardware, we are optimistic about the viability of our approach for addressing these problems. 

\section*{Acknowledgments}
Discussions with Norah Hoffmann, James Misewich and Louis Terminello are gratefully acknowledged. This work was supported by both the Division of Materials Sciences and Engineering,  Office of Basic Energy Sciences, US Department of Energy under Contract No. DE-SC0012704 (CL, RK, and AR under BNL FWP PM-062) and the Division of Chemical Sciences, Geosciences, \& Biosciences, Office of Basic Energy Sciences, US Department of Energy  under Contract No. DE-SC0012704 (TM and PL under BNL FWP CO-040). 
LH acknowledges partial support from the U.S. Department of Energy, Office of Science, National Quantum Information Science Research Centers, Co-design Center for Quantum Advantage (C2QA) under contract number DE-SC0012704.
Classical computations in this work were performed using computational resources at the Center for Functional Nanomaterials at Brookhaven National Laboratory under Contract No. DE-SC0012704. This research used resources of the Oak Ridge Leadership Computing Facility, which is a DOE Office of Science User Facility supported under Contract DE-AC05-00OR22725. 

\bibliography{library}

\clearpage
\section*{Methods}
\pagenumbering{arabic}

\makeatletter
\renewcommand {\thesection}{M\@arabic\c@section}
\renewcommand {\thefigure}{M\@arabic\c@figure}
\renewcommand {\theequation}{M\@arabic\c@equation}
\renewcommand {\thetable}{M\@arabic\c@table}

\def\rhco{{Rh\textsubscript{1}Co\textsubscript{3}}}
\def\zsm{{Rh\textsubscript{1}Co\textsubscript{3}-ZSM-5}}

\makeatother
\setcounter{secnumdepth}{1}

\setcounter{section}{0}
\setcounter{figure}{0}
\setcounter{equation}{0}
\setcounter{table}{0}

\title{Active-Space Construction for CO Adsorption on the \rhco~Cluster for Quantum Computation: Supplemental Material}

\section{Classical Electronic-Structure Calculations}\label{sec:chem_methods}

\subsection{Periodic DFT and cluster truncation}
Geometry optimizations were performed with spin-polarized periodic DFT as implemented in VASP~5.4.4~\cite{Kresse1996}, driven through the Atomic Simulation Environment (ASE)~\cite{Larsen2017}. Core-valence interactions were described with the projector augmented-wave (PAW) method~\cite{Blochl1994, Kresse1999} using the recommended PAW setups, and exchange-correlation effects with the RPBE functional~\cite{Hammer1999} supplemented by Grimme's D3 dispersion correction with zero damping~\cite{Grimme2010}. A plane-wave cutoff of 450~eV, Gaussian smearing of 0.05~eV and an electronic convergence threshold of $10^{-5}$~eV were used. Structures were relaxed with the BFGS algorithm until the residual forces were below 0.03~eV/\AA.

The \zsm~model consists of a ZSM-5 framework of 95 Si, 1 Al and 192 O atoms in a $20.26\times19.92\times13.37$~\AA$^3$ cell, sampled at the $\Gamma$ point and hosting the \rhco~active site identified experimentally~\cite{yuan2025controlling}. To construct the \rhco~cluster and the CO/\rhco~complex, the corresponding coordinates were extracted from the relaxed \zsm~and CO/\zsm~structures, the ZSM-5 framework was removed, and both structures were re-relaxed in the same cell. CO, the \rhco~cluster, and the CO/\rhco~complex were computed with an $8\times8\times8$ Monkhorst-Pack $k$-point mesh.

\subsection{Gaussian-basis calculations and counterpoise correction}
All finite-cluster calculations were carried out with PySCF~2.11~\cite{Sun2018pyscf, Sun2020pyscf} at the plane-wave-optimized geometry of the CO/\rhco~complex. The GTH-DZVP-MOLOPT-SR basis set~\cite{VandeVondele2007} was used for all elements, together with the corresponding GTH-PBE pseudopotentials~\cite{Goedecker1996, Hartwigsen1998}, so that only valence electrons are treated explicitly (78 electrons in 130 spatial orbitals for the CO/\rhco~complex). All finite-cluster calculations used a neutral closed-shell singlet reference, so that every active-space Hamiltonian, and the corresponding qubit problem, lies in a single fixed-spin sector. Restricted Hartree-Fock (RHF) solutions were obtained with a damped, level-shifted first stage (convergence $10^{-6}$~Ha), followed by second-order (Newton) refinement to $10^{-8}$~Ha. MP2 and CCSD calculations correlated all valence electrons, with a CCSD energy convergence threshold of $10^{-7}$~Ha.

CO and the \rhco~cluster were evaluated at their geometries within the CO/\rhco~complex. To remove basis-set superposition error, binding energies were corrected with the Boys-Bernardi counterpoise scheme~\cite{Boys1970}: each fragment was computed in the full basis of the CO/\rhco~complex by placing ghost basis functions (without nuclei or electrons) on the atoms of the partner fragment, as in Eq.~(\ref{eq:3}) of the main text.
\begin{figure}
    \centering
    \includegraphics[width=\columnwidth]{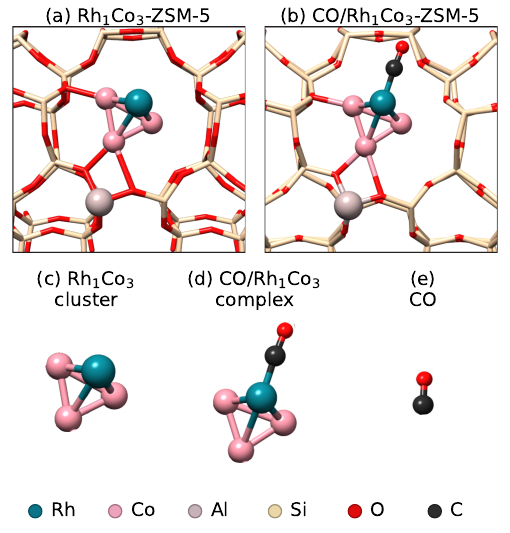}
    \caption{\label{fig:structures}Optimized structures of (a) \zsm, (b) CO/\zsm, (c) the \rhco~cluster, (d) the CO/\rhco~complex and (e) gas-phase CO. Panels (a) and (b) show the region of the ZSM-5 framework around the \rhco~site, with the framework drawn as sticks. Panels (c) and (d) are drawn on a common scale.}
\end{figure}
\subsection{Active-space selection}
Active spaces were built by treating the occupied and virtual sectors separately, following the density-difference and natural-orbital (DD+NO) strategy of Ref.~\cite{gujarati2023quantum}.

\textit{Occupied orbitals.} The adsorption-induced density difference was evaluated in the AO basis of the CO/\rhco~complex as $\Delta\mathbf{D} = \mathbf{D}_{\rm CO/Rh_1Co_3} - \mathbf{D}_{\rm CO}^{\rm ghost} - \mathbf{D}_{\rm Rh_1Co_3}^{\rm ghost}$, where the fragment RHF densities were computed in the presence of ghost functions on the partner fragment. Each canonical occupied RHF orbital $\mathbf{c}_i$ of the CO/\rhco~complex was scored by $w_i = |\mathbf{c}_i^{\top}\mathbf{S}\,\Delta\mathbf{D}\,\mathbf{S}\,\mathbf{c}_i|$, with $\mathbf{S}$ the AO overlap matrix. Each orbital was then assigned to CO or to the \rhco~cluster according to its Mulliken population. Unlike Ref.~\cite{gujarati2023quantum}, the orbitals were not localized before ranking. For a given total number of occupied orbitals (N02--N10) and CO:\rhco~partition, the highest-scoring orbitals of each fragment type were retained. The corresponding occupied orbitals of the separate CO and \rhco~cluster calculations were identified as those with maximal projection onto the selected orbitals of the CO/\rhco~complex. The N08 selection, with two CO-type and six \rhco-type orbitals (CO2:Rh6), was used in all subsequent calculations.

\textit{Virtual orbitals.} Natural orbitals were obtained from a CCSD calculation in which the eight selected occupied orbitals and all virtual orbitals were correlated, while the remaining occupied orbitals were kept frozen. The virtual block of the unrelaxed CCSD one-particle density matrix was diagonalized, and the resulting virtual NOs were ordered by decreasing occupation number. This was done separately for the CO/\rhco~complex, CO, and the \rhco~cluster. For comparison, canonical virtual orbitals ordered by orbital energy were used as an alternative virtual basis.

\textit{Balanced growth.} Active spaces of the CO/\rhco~complex were grown by adding occupied and virtual orbitals in pairs until all eight selected occupied orbitals were included; beyond that point, only virtual orbitals were added. For each active space of the CO/\rhco~complex, the active spaces of CO and the \rhco~cluster were chosen so that $n_{\rm occ}^{\rm CO/Rh_1Co_3} = n_{\rm occ}^{\rm CO} + n_{\rm occ}^{\rm Rh_1Co_3}$ and $n_{\rm vir}^{\rm CO/Rh_1Co_3} = n_{\rm vir}^{\rm CO} + n_{\rm vir}^{\rm Rh_1Co_3}$. Among all such exact partitions, the one with the CO:\rhco~virtual ratio closest to the target ratio (1:1 to 1:5) was selected. This keeps the active spaces of the three systems size-consistent at every point of Figs.~\ref{fig:orbital_plots} and~\ref{fig:canonical_vs_NO} of the main text.
\begin{table*}
\begin{ruledtabular}
\label{tab:noiseless_energies}
\begin{tabular}{l c c r r c c}
System & $L$ & $N$ & $E_T$ (eV) & $E_f$ (eV) & $|\Delta E|$ (eV) & $|\Delta E / E_T|$ \\
\hline
CO & 4 & 4 & $-578.087914$ & $-578.087912$ & $1.32 \times 10^{-6}$ & $2.29 \times 10^{-9}$ \\
 &  & 5 &  & $-578.087914$ & $2.58 \times 10^{-8}$ & $4.46 \times 10^{-11}$ \\
 &  & 6 &  & $-578.087914$ & $1.71 \times 10^{-8}$ & $2.96 \times 10^{-11}$ \\
\hline
\rhco~cluster & 8 & 4 & $-14750.301330$ & $-14750.283770$ & $1.76 \times 10^{-2}$ & $1.19 \times 10^{-6}$ \\
 &  & 5 &  & $-14750.299189$ & $2.14 \times 10^{-3}$ & $1.45 \times 10^{-7}$ \\
 &  & 6 &  & $-14750.299602$ & $1.73 \times 10^{-3}$ & $1.17 \times 10^{-7}$ \\
 &  & 7 &  & $-14750.299128$ & $2.20 \times 10^{-3}$ & $1.49 \times 10^{-7}$ \\
 &  & 8 &  & $-14750.300410$ & $9.20 \times 10^{-4}$ & $6.24 \times 10^{-8}$ \\
\hline
CO/\rhco~complex & 12 & 8 & $-15329.537102$ & $-15329.445368$ & $9.17 \times 10^{-2}$ & $5.98 \times 10^{-6}$ \\
 &  & 9 &  & $-15329.534259$ & $2.84 \times 10^{-3}$ & $1.85 \times 10^{-7}$ \\
 &  & 10 &  & $-15329.534344$ & $2.76 \times 10^{-3}$ & $1.80 \times 10^{-7}$ \\
 &  & 11 &  & $-15329.536057$ & $1.04 \times 10^{-3}$ & $6.82 \times 10^{-8}$ \\
 &  & 12 &  & $-15329.536184$ & $9.18 \times 10^{-4}$ & $5.99 \times 10^{-8}$ \\
\end{tabular}
\end{ruledtabular}
\caption{\label{tab:noiseless_energies} Energies obtained using CASCI, denoted by $E_T$, and those obtained by optimizing the parametrized quantum circuit in the absence of noise, denoted by $E_f$. The absolute and relative errors for a given Hamiltonian governing~$L$ qubits are also shown as a function of the number of layers~($N$).}

\end{table*}
\subsection{CASCI and qubit Hamiltonians}
For each active space, the frozen occupied orbitals were kept doubly occupied and the excluded virtual orbitals empty. Their mean-field contribution was folded, together with the nuclear repulsion, into a scalar core energy and an effective one-electron operator. The resulting active-space Hamiltonian was diagonalized with the spin-adapted singlet FCI solver of PySCF (CASCI; convergence $10^{-8}$~Ha). A five-root diagnostic confirmed that the lowest root was retained. For the hardware calculations, the NO active spaces CAS(2e,2o) for CO, CAS(4e,4o) for the \rhco~cluster and CAS(6e,6o) for the CO/\rhco~complex were used. These correspond to 4, 8 and 12 qubits and form a balanced triple: the CO/\rhco~complex holds three occupied and three virtual orbitals, CO one of each, and the \rhco~cluster two of each. The one- and two-electron integrals and the core energy (included as a constant shift) were exported to OpenFermion~\cite{mcclean2019openfermionelectronicstructurepackage} and mapped to qubit operators with the Jordan-Wigner transformation, without qubit tapering.

\section{Quantum Simulation}
\label{sec:methods_qc}

As explained in the main text of the manuscript, the noiseless simulations are done within the matrix product state framework without referring to any specific quantum hardware architecture. The results are given in Table~\ref{tab:noiseless_energies} for the three different molecular Hamiltonians. For each case, the energy is shown as a function of the number of layers. After the parameters from the noiseless simulations are obtained, the corresponding circuit is transformed to be compatible with the Qiskit framework for implementation on IBM QPUs. To that end, we need to account for the endian differences between the noiseless simulations and the qubit and gate ordering in Qiskit. With the circuit constructed, the resulting parameters from the noiseless simulations are then assigned to a template circuit accounting for any phase factors or sign differences between the Qiskit rotational gates and the gates from the noiseless simulation. 

Each of the Jordan-Wigner mapped Hamiltonians, originally formatted using OpenFermion, are converted to the Qiskit formatting. The individual observables are grouped using qubit-wise commuting Paulis to reduce the number of basis measurements (see Table ~\ref{tab:qc_details} for observable reductions). The resulting reduced Hamiltonians are represented by arrays of integer bases where $I = 0, Z=1, X=2,\rm and~ Y=3$, and decoding dictionary for post-processing the expectation values back into their original values with their corresponding Hamiltonian coefficients.

\begin{figure}
    \centering
    \includegraphics[width=1.\columnwidth]{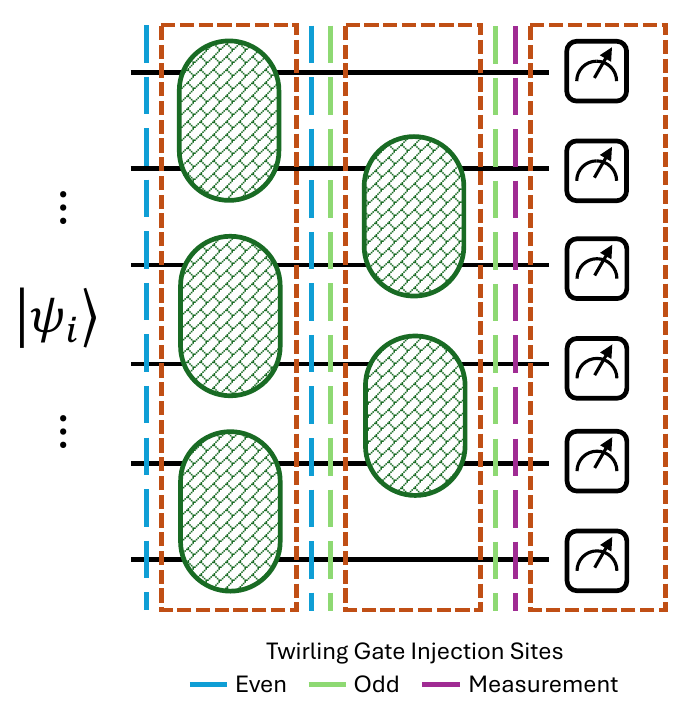}
    \caption{Small example circuit diagram to demonstrate the unique layer boxing. The layer boxes are represented by the orange dashed lines for the even/odd unitary layers and the terminal measurements. The references for inserting the noise-inverting twirling gates during sampling are shown as the longer dashed lines. The even~(odd) layers are shown in blue~(green) and the TREX gates are depicted in purple.}
    \label{fig:boxing}
\end{figure}

The constructed circuits are then transpiled and formatted for execution on the IBM QPUs. Each of the circuits is transpiled into the basis gates of the intended QPU (here that is \texttt{ibm\_phoenix}) and then the best qubit-layout is identified. We did this two ways to ensure we find an optimal layout. The circuit is compiled through a preset Qiskit pass manager with the optimization level at the highest level (3) and the final qubit layout is extracted. This layout is then compared to layouts selected by finding a chain of low-error qubits by examining the backend coupling map testing the estimated fidelity. This comparison is done 100 times and the qubit layout with the best estimated initial fidelity is selected for final compilation into an ISA circuit that can be executed on the QPUs. Each of the ISA circuits are then run through a boxing pass manager that will identify and annotate the unique two-qubit connection layers and the terminal measurements. A simple ansatz such as the Euler-Cartan ansatz will generate three boxes, one for the even two-qubit layer, odd two-qubit layer, and measurements. The extracted two-qubit connections are used to reduce the size of the noise model job to conserve QPU resources and the box annotation are references to the locations where the noise-inverting gates are injected for PEC and the twirling gate applications for TREX~\cite{van_den_Berg_2023, vandenberg2022trex}. An example circuit is shown in Fig.~\ref{fig:boxing} to display the noise-inverting injection sites, the referenced even/odd two-qubit unitary layers, and the measurements to be twirled.

To manage QPU resources and prevent noise model drift, we need to split the total amount of circuits into batches that will execute in IBM by opening up a Batch session, submit a noise learner job, and then submit the QuantumProgram using Qiskit Executor to collect the circuit expectation values. Since there is a time limit on the amount of time a Batch session can be open with IBM, it is crucial to manage the calculation time and the submission time of the batched jobs. To ensure the accuracy of the model and prevent drift in the error values, it is imperative that the quantum circuit is executed as close as possible to the run of our noise model. Since the submission of the \texttt{NoiseLearnerV3} job will open the Batch session and start the corresponding timer, the shared circuit dependencies needed for PEC + SLC are computed beforehand. The lightcone bounds need to be obtained for every observable in the Hamiltonian, not just the combined commuting bases. The majority of these calculations do not rely on each other and can be performed in parallel. Each of the individual lightcones will share backwards bounds, so this is calculated once. The forward bounds of the lightcones are then evaluated while taking into account the limits on the speed of information propagation through the circuit. Subsequently, the backward and forward bounds are merged to create the lightcones for the observables~\cite{tran2023localityerrormitigationquantum, eddins2024lightconeshadingclassicallyaccelerated}.

With the initial lightcone bounds calculated, the noise learning job is submitted using the \texttt{NoiseLearnerV3} available through Qiskit. The job is submitted to build a noise model for the unique two-qubit connections that we identified during transpilation to provide updated noise rates for the lightcone bounds calculations and to estimate the sampling budget needed for PEC. The submitted options with the \texttt{NoiseLearnerV3} were 128 randomizations, 32 shots per randomization, for a max layer depth matching our circuits, and include pre and post circuit error detection checks to improve the accuracy of the noise model. Specifically, bit flip checks are conducted on the qubits at the edge of our qubit layout using the \texttt{xslow} x-pulse. The resulting Pauli-Lindblad Map (PLM) is mapped to the annotated references from the boxed circuit. The references to the PLM are also used to update the merged lightcone bounds, calculate the local scales, and the estimated sampling cost ($\gamma^2$) is calculated. The local scales look at each possible noise error in the circuit and estimate the resources needed to correct that error. These corrections are then ranked to determine the errors that are worthwhile to correct and selects a subset to reduce the bias by a selected amount~\cite{eddins2024lightconeshadingclassicallyaccelerated}. For our data, we selected the bias of $0.5\%$. With the selected bias introduced to the lightcone, the new and reduced sampling budget is calculated by $K_{\rm base} = \left\lceil\gamma^2/(\epsilon^2~\cdot~S)\right\rceil$ where $\epsilon$ and $S$ are the chosen accuracy and the shots per randomization respectively. Here the chosen accuracy was the same as the selected bias for the shaded lightcones, $\epsilon=0.005$. The sampling budget is finalized with $K = \max\!\left(2^{12},\; 2^{\left\lceil \log_2\! K_{\rm base} \right\rceil}\right)$ for increasing the sampling budget increasing accuracy. For our results, $K$ did not exceed $2^{14}$.

Now with the bounds, local scales, and the sampling budget calculated we can build the \texttt{QuantumProgram} in Qiskit Executor. First, build a shared template circuit and its sampling specifications (\texttt{samplex}) using Samplomatic~\cite{samplomatic}. The template circuit is then wrapped with error detection checks using a Pass Manager. The error detection includes non-Markovian error checks on the active qubit registers and the adjacent spectator qubits by applying measurement based tests to determine if the qubit's state is corrupted by a non-Markovian error source~\cite{ibm_postselection_non_markovian}. Our protocol uses the \texttt{xslow} x-pulse type to be consistent with selection of the slow two-qubit gates selection from the calibration data of \texttt{ibm\_phoenix}. The slow two-qubit gates are selected for their advantage with error mitigation techniques~\cite{ibm_specially_calibrated_instructions}. To construct the inputs for the sampling specifications, we define a Python dictionary with noise scales from the noise model and mapped to the individual per-basis local scales for the observables. The local scales are stacked so each noise key is a 2D array when submitted with basis changes to the \texttt{QuantumProgram}~\cite{ibm_executor_broadcasting}. The shaping of these inputs are important to keep the size of the submission to the QPU small allowing all of the measurement transformation to be done by IBM at the time of data collection on the QPU. The sampling specifications are then appended to the \texttt{QuantumProgram} and submitted with Executor to IBM.

When the resulting jobs return from the QPU, the data is run through a post-processing pipeline to perform the TREX readout error mitigation and the PEC + SLC rescaling~\cite{vandenberg2022trex, temme2017pec, van_den_Berg_2023, eddins2024lightconeshadingclassicallyaccelerated}. As the results are run through the pipeline, we track the energy convergence and energy variance as a function of the number of randomizations in our sampling budget (see Fig.~\ref{fig:pec_ibm}).

\section{Fault-tolerant Resource Estimation}

Here we provide details of resource estimation for a fault-tolerant implementation of the ansatz circuit with $L = N = 10^3$. This size corresponds to about 500 orbitals. This is the scale of the full orbital space of an active center with about 20 metal atoms, scaling from the 100 orbitals of the present system. We assume the surface code with lattice surgery, a physical error rate $p = 10^{-3}$, a threshold $p_{th} = 10^{-2}$, a cycle time $t_{\rm cyc} = 1\;\mu$s and a reaction time $t_r = 10\;\mu$s~\cite{Gidney2025}. In what follows, we present magic state distillation following Ref.~\cite{Fowler2012} with updated parameters, and compare it with magic state cultivation~\cite{Gidney2024} as an input to distillation.

\textit{Circuit and $T$ count.} Each of the $N$ layers of the ansatz on $L$ qubits contains $2L$ single-qubit $Z$ rotations, $2(L-1)$ $XX+YY$ rotations and $L-1$ $ZZ$ rotations, so the circuit contains
\be
N_{\rm rot} = (5L-3)N = 5.0 \times 10^6
\ee
arbitrary-angle rotations for $L = N = 10^3$. Compiling a few layers with Qiskit~\cite{qiskit2024} gives a rotation depth of $6N+1$ for $N$ layers, independent of $L$, so that
\be
D_{\rm rot} = 6N + 1 = 6001,
\ee
i.e., on average $N_{\rm rot}/D_{\rm rot} \simeq 833$ rotations act in parallel. Each rotation is synthesized into Clifford and $T$ gates~\cite{RossSelinger2016}; to a precision $\varepsilon$ it requires
\be
k = \lceil 3 \log_2(1/\varepsilon) \rceil
\ee
$T$ gates. Synthesis errors add at most linearly, so we require $N_{\rm rot}\,\varepsilon \le \delta$, where $\delta = 0.1$ is the error we allow for each contribution to the total error. This gives $\varepsilon = \delta/N_{\rm rot} = 2.0 \times 10^{-8}$ and $k = 77$, so that the circuit has
\be
N_T = k\,N_{\rm rot} = 3.85 \times 10^8
\ee
$T$ gates. Synthesizing a random sample of 160 rotations of the compiled circuit to this precision confirms this (mean 77.0 $T$ gates per rotation). The $T$ gates along the circuit are sequential and each takes the reaction time $t_r$, so the minimal run time is
\be
t_c = D_{\rm rot}\,k\,t_r = 4.62\ {\rm s}.
\ee

\textit{Error budget.} Following Ref.~\cite{Fowler2012}, each contribution to the error of a magic state is compared separately with the target error per state,
\be
P_{A_L} = \delta/N_T = 2.6 \times 10^{-10},
\ee
and the synthesis and memory errors are each held below $\delta$. The computation then succeeds with probability at least $1-4\delta = 0.6$.

\textit{Distillation.} We take an injection error $P_I = 6 \times 10^{-4}$ of the raw magic state~\cite{Gidney2023hook,Gidney2024}. One round of 15-to-1 distillation then gives an output error, due to injection errors, of
\be
P_1 = 35\,P_I^3 = 7.6 \times 10^{-9},
\ee
which is above $P_{A_L}$ (a single round suffices only up to $L = N \approx 200$), so we use two rounds. The first round consists of 15 factories of 16 logical qubits each, run for $10\,d_1$ cycles at code distance $d_1$. Their outputs feed one final factory of 16 logical qubits, run for $10\,d_A$ cycles at code distance $d_A$. The logical error per patch per cycle is~\cite{GidneyEkera2021,GoogleQAI2025}
\be
P_L(d) = 0.1\,(p/p_{th})^{(d+1)/2}.
\ee
Logical errors in the first round add to the error of its output states, giving $P_1 + 300\,d_1 P_L(d_1)$, where $300\,d_1$ is 15 factories times 16 logical qubits times $5d_1/4$ cycles~\cite{Fowler2012}. The second round suppresses this error cubically, so its output error is
\be
P_2 = 35\,[P_1 + 300\,d_1 P_L(d_1)]^3.
\ee
The smallest odd $d_1$ with $P_2 < P_{A_L}$ is $d_1 = 13$, for which the first-round output error is $3.9 \times 10^{-5}$ and $P_2 = 2.1 \times 10^{-12}$. Since the second round is the final round, its logical errors add linearly~\cite{Fowler2012}, and give an error
\be
P_{\rm log} = 20\,d_A P_L(d_A),
\ee
where the factor $20\,d_A$ is 16 logical qubits times $5d_A/4$ cycles. The smallest odd $d_A$ with $P_{\rm log} < P_{A_L}$ is $d_A = 23$, with $P_{\rm log} = 4.6 \times 10^{-11}$, so the total error per state, $P_2 + P_{\rm log} = 4.8 \times 10^{-11}$, is below $P_{A_L}$. A factory of $15 \times 16 = 240$ patches at distance $d_1$ and 16 patches at distance $d_A$ then has
\be
n_A &=& 240 \times 2(d_1+1)^2 + 16 \times 2(d_A+1)^2\\\nn
&=& 1.13 \times 10^5
\ee
physical qubits. Taking the two rounds one after the other produces one state in a time
\be
t_A = 10\,(d_1 + d_A)\,t_{\rm cyc} = 360\ \mu{\rm s}.
\ee
A single factory would need $N_T t_A = 1.4 \times 10^5$ s (1.6 days) to produce all $T$ states. To supply them within the minimal run time $t_c$ we need
\be
N_A = N_T t_A/t_c = 3.0 \times 10^4
\ee
factories in parallel, with a total of $N_A n_A = 3.4 \times 10^9$ physical qubits. Repeated injection attempts and discarded runs (about $1\%$) are neglected~\cite{Fowler2012}.

\textit{Cultivation-assisted distillation.} We use the simulations of Ref.~\cite{Gidney2024} of $T$ states under uniform depolarizing noise at $p = 10^{-3}$, with fault distance 5 and a final code distance $d_2 = 15$. They give an error per state $P_C = 2 \times 10^{-9}$ and an expected volume $V_C = 6.6 \times 10^4$ qubit$\cdot$rounds per kept state, including discarded attempts. We take a cultivation unit to be one distance-15 patch of $n_C = 2(d_2+1)^2 = 512$ physical qubits, which produces a state in a time $t_C = V_C\,t_{\rm cyc}/n_C = 129\ \mu$s. Here $P_C$ is larger than $P_{A_L}$ by a factor of 8, so cultivation alone is not sufficient for $L = N = 10^3$ (it is sufficient up to $L = N \approx 350$).

Similarly to Ref.~\cite{Gidney2025}, where cultivated states are the input of a downstream 8T-to-CCZ factory, here we use one round of 15-to-1 distillation with 15 cultivated states as input, in place of raw injected states. The input error is now $P_C$, so the output error due to input errors, $35\,P_C^3 = 2.8 \times 10^{-25}$, is negligible, and the error per state is the logical error $P_{\rm log}$ of the single round, as above. The smallest odd $d_A$ with $P_{\rm log} < P_{A_L}$ is again $d_A = 23$, with $P_{\rm log} = 4.6 \times 10^{-11}$. The factory runs for $t'_A = 10\,d_A\,t_{\rm cyc} = 230\ \mu$s, during which its 15 input states must be cultivated, which requires
\be
m = \lceil 15\,t_C/t'_A \rceil = 9
\ee
cultivation units per factory. A factory, including its cultivation units, then has
\be
n'_A = 16 \times 2(d_A+1)^2 + m\,n_C = 2.30 \times 10^4
\ee
physical qubits. The number of factories needed to supply all $T$ states within $t_c$ is $N'_A = N_T t'_A/t_c = 1.9 \times 10^4$, with a total of $N'_A n'_A = 4.4 \times 10^8$ physical qubits. For a volume $V = 2V_C$ per state, expected for the full $T$ gate~\cite{Gidney2024}, $m = 17$ and the total is $5.2 \times 10^8$. We neglect the cost of moving the cultivated states, produced at distance 15, into the distance-$d_A$ factory.

\textit{Computational qubits and Cliffords.} We allocate one routing patch per data patch~\cite{LitinskiGame2019}, i.e., $2L = 2000$ patches, with the smallest odd distance $d_q$ for which the logical memory error over the run stays below $\delta$,
\be
P_L(d_q) \times 2L \times T_{\rm run}/t_{\rm cyc} < \delta.
\ee
For $N_u$ factories ($N_u = N_A$ or $N'_A$), each needing a time $t_u$ per state ($t_A$ or $t'_A$), the run time is the longer of $t_c$ and the time the factories need to supply all $T$ states,
\be
T_{\rm run} = \max(t_c,\, N_T t_u/N_u).
\ee
The computational patches then use
\be
n_q = 2L \times 2(d_q+1)^2
\ee
physical qubits, and the total number of physical qubits is $N_u n_u + n_q$, with $n_u = n_A$ or $n'_A$. This gives $d_q = 19$ and $n_q = 1.6 \times 10^6$ at the minimal time, for a total of $3.4 \times 10^9$ physical qubits for distillation and $4.4 \times 10^8$ for cultivation-assisted distillation. For a single factory, $d_q = 29$ and $n_q = 3.6 \times 10^6$, for a total of $3.7 \times 10^6$ and $3.6 \times 10^6$ physical qubits and a run time of 1.6 and 1.0 days, respectively. A logical Clifford operation is a lattice-surgery step of about $d_q$ cycles~\cite{LitinskiGame2019}; with a Clifford depth of $\simeq 16$ per layer, the Cliffords add $16\,N d_q t_{\rm cyc} \simeq 0.30$ s at the minimal time, for a total of about $4.9$ s. The resources for both methods are summarized in Table~\ref{table:dist_cult}.

\textit{Scaling.} The number of factories can be written as
\be
N_A = \frac{N_T t_A}{t_c} = \frac{N_{\rm rot}}{D_{\rm rot}}\,\frac{t_A}{t_r} \simeq \frac{5L-3}{6}\,\frac{t_A}{t_r},
\ee
so it grows linearly with $L$ and is independent of $N$, up to the logarithmic dependence of $k$, $d_1$ and $d_A$, while $t_c \propto N$. For comparison, for $L = N = 50$ a single round suffices, and the circuit needs $7.3 \times 10^6$ physical qubits and about $0.17$ s.

\begin{table}
\begin{center}
\setlength{\tabcolsep}{2pt}
\begin{tabular}{ |l||c|c| }
 \hline
 & Distillation & \shortstack{Cultivation-assisted\\distillation} \\
 \hline
 \hline
 Target $P_{A_L}$ & \multicolumn{2}{c|}{$2.6 \times 10^{-10}$} \\
 \hline
 Distillation rounds & 2 & 1 \\
 \hline
 Input error & $P_I = 6 \times 10^{-4}$ & $P_C = 2 \times 10^{-9}$ \\
 \hline
 $d_1$ (first round) & 13 & --- \\
 \hline
 $d_A$ (final round) & 23 & 23 \\
 \hline
 $m$ & --- & 9 \\
 \hline
 $P$ & $4.8 \times 10^{-11}$ & $4.6 \times 10^{-11}$ \\
 \hline
 $V$ (qubit$\cdot$rounds) & $4.1 \times 10^7$ & $5.3 \times 10^6$ \\
 \hline
 $n_u$ & $1.13 \times 10^5$ & $2.30 \times 10^4$ \\
 \hline
 $t_u$ (s) & $3.6 \times 10^{-4}$ & $2.3 \times 10^{-4}$ \\
 \hline
 \hline
 $d_q$ (1 unit) & 29 & 29 \\
 \hline
 $n_q$ (1 unit) & $3.6 \times 10^6$ & $3.6 \times 10^6$ \\
 \hline
 $T_{\rm run}$ (1 unit) (s) & $1.4 \times 10^5$ & $8.8 \times 10^4$ \\
 \hline
 $n_u + n_q$ & $3.7 \times 10^6$ & $3.6 \times 10^6$ \\
 \hline
 \hline
 $N_u$ & $3.0 \times 10^4$ & $1.9 \times 10^4$ \\
 \hline
 $d_q$ ($N_u$ units) & 19 & 19 \\
 \hline
 $n_q$ ($N_u$ units) & $1.6 \times 10^6$ & $1.6 \times 10^6$ \\
 \hline
 $T_{\rm run}$ ($N_u$ units) (s) & 4.6 & 4.6 \\
 \hline
 $N_u n_u$ & $3.4 \times 10^9$ & $4.4 \times 10^8$ \\
 \hline
 $N_u n_u + n_q$ & $3.4 \times 10^9$ & $4.4 \times 10^8$ \\
 \hline
\end{tabular}
\end{center}
\caption{Magic state distillation (two rounds, following Ref.~\cite{Fowler2012}) versus cultivation-assisted distillation (one round of 15-to-1 distillation with cultivated states~\cite{Gidney2024} as input) for the fault-tolerant implementation of the Euler-Cartan circuit with $L = N = 10^3$ using the surface code, at a physical error rate $p = 10^{-3}$ ($p/p_{th} = 10^{-1}$), with a cultivation volume $V_C$ per state. Unit: a distillation factory ($n_u = n_A$, $t_u = t_A$, $N_u = N_A$) or a cultivation-assisted factory including its cultivation units ($n_u = n'_A$, $t_u = t'_A$, $N_u = N'_A$). Input error: error of the states entering the first round, raw injected states ($P_I$) or cultivated states ($P_C$). $d_1$, $d_A$: code distances of the first and final round of distillation. $m$: number of cultivation units per factory. $P$: error rate per $T$ state, to be compared with the target $P_{A_L}$. $V$: spacetime volume per $T$ state, $n_u t_u/t_{\rm cyc}$. $n_u$: physical qubits per unit. $t_u$: time per $T$ state for one unit. $d_q$: distance of the computational patches. $n_q$: physical qubits for the computational patches. $T_{\rm run}$: total run time. $N_u$: number of units run in parallel. $N_u n_u$: physical qubits for all units. $n_u + n_q$ and $N_u n_u + n_q$: total physical qubits with one unit and with $N_u$ units. Rows labeled ``1 unit'' and ``$N_u$ units'' refer to a single unit and to $N_u$ units in parallel, respectively.}
\label{table:dist_cult}
\end{table}

\label{sec:FT_methods}

Note that the results described in this section are conservative estimates based on the described Euler-Cartan circuit ansatz. The latter, in its current form, is not optimized for implementation on quantum hardware at the onset of the fault-tolerant era. Indeed, modification of the ansatz to directly minimize rotations requiring T gates would likely lead to lower resource requirements. We leave an in-depth analysis of this interesting problem for the future. 

\section{Details of Molecular Structures}

\label{sec:molecular_structure}
Figure~\ref{fig:structures} shows the optimized structures of the full periodic \zsm~and CO/\zsm~models and of the \rhco~cluster, the CO/\rhco~complex and CO used in the finite-cluster calculations. The atomic coordinates are listed in Tables~\ref{tab:coords_small}--\ref{tab:coords_cozsm}.

% Coordinates generated from the final VASP structures (qn.traj); do not edit by hand.
\begin{table}
\caption{\label{tab:coords_small}Cartesian coordinates (\AA) of the optimized \rhco~cluster, CO/\rhco~complex and gas-phase CO. The cluster and complex were relaxed in the $20.265\times19.917\times13.372$~\AA$^3$ cell of the \zsm~model. In the Gaussian-basis calculations, CO and the \rhco~cluster were taken at their geometries within the CO/\rhco~complex.}
\begin{ruledtabular}
\begin{tabular}{lrrr}
Atom & $x$ & $y$ & $z$ \\
\hline
\multicolumn{4}{l}{\textit{\rhco~cluster}} \\
Rh & 10.7116 & 4.6732 & 8.8877 \\
Co & 12.1242 & 5.8329 & 7.0955 \\
Co & 12.2547 & 6.3684 & 9.1809 \\
Co & 12.6256 & 3.8797 & 7.8571 \\
\hline
\multicolumn{4}{l}{\textit{CO/\rhco~complex}} \\
Rh & 10.6786 & 4.8157 & 9.2918 \\
Co & 12.1301 & 5.6302 & 7.1450 \\
Co & 12.3684 & 6.4545 & 9.1047 \\
Co & 12.4461 & 3.7569 & 8.1374 \\
O & 10.9293 & 3.8252 & 12.1191 \\
C & 10.7361 & 4.2083 & 11.0238 \\
\hline
\multicolumn{4}{l}{\textit{CO}} \\
O & 10.0000 & 10.0000 & 11.1493 \\
C & 10.0000 & 10.0000 & 10.0010 \\
\end{tabular}
\end{ruledtabular}
\end{table}
% \newpage
\clearpage
\onecolumngrid
{\footnotesize
\begin{longtable}{rlrrr@{\hspace{1.2em}}rlrrr@{\hspace{1.2em}}rlrrr}
\caption{\label{tab:coords_zsm}Cartesian coordinates (\AA) of the optimized \zsm~model (292 atoms) in an orthorhombic cell with $a=20.265$, $b=19.917$ and $c=13.372$~\AA.}\\
\hline\hline No. & Atom & $x$ & $y$ & $z$ & No. & Atom & $x$ & $y$ & $z$ & No. & Atom & $x$ & $y$ & $z$ \\ \hline\endfirsthead
\hline\hline No. & Atom & $x$ & $y$ & $z$ & No. & Atom & $x$ & $y$ & $z$ & No. & Atom & $x$ & $y$ & $z$ \\ \hline\endhead
\hline\hline\endlastfoot
1 & O & 10.2708 & 1.1973 & 9.5717 & 2 & O & 10.0817 & 18.7069 & 3.8425 & 3 & O & 20.1709 & 18.5203 & 2.8433 \\
4 & O & 0.1046 & 1.4517 & 10.6773 & 5 & O & 10.0315 & 11.1252 & 3.7987 & 6 & O & 10.2303 & 8.7550 & 9.4717 \\
7 & O & 0.1294 & 8.6176 & 10.5085 & 8 & O & 20.1971 & 11.2538 & 2.7749 & 9 & O & 7.9025 & 1.3263 & 10.6831 \\
10 & O & 12.4383 & 18.4558 & 2.6889 & 11 & O & 2.2594 & 18.6202 & 4.0428 & 12 & O & 18.1220 & 1.2282 & 9.3690 \\
13 & O & 12.3876 & 11.2988 & 2.6349 & 14 & O & 7.9265 & 8.6885 & 10.6736 & 15 & O & 18.0387 & 8.6409 & 9.3219 \\
16 & O & 2.2512 & 11.2336 & 4.0059 & 17 & O & 8.4050 & 2.7312 & 8.4906 & 18 & O & 11.9094 & 17.1110 & 4.9238 \\
19 & O & 1.9570 & 17.2042 & 1.8190 & 20 & O & 18.1832 & 2.6478 & 11.5979 & 21 & O & 11.9653 & 12.5523 & 4.9270 \\
22 & O & 8.2884 & 7.2389 & 8.4830 & 23 & O & 18.3870 & 7.2179 & 11.5294 & 24 & O & 1.9590 & 12.6774 & 1.8151 \\
25 & O & 8.1968 & 0.0579 & 8.3327 & 26 & O & 12.2556 & 19.7446 & 5.0110 & 27 & O & 1.9027 & 19.8849 & 1.7284 \\
28 & O & 18.4141 & -0.0152 & 11.7374 & 29 & O & 12.1300 & 9.8699 & 4.8618 & 30 & O & 8.1422 & 9.9057 & 8.2854 \\
31 & O & 18.3683 & 9.9001 & 11.6523 & 32 & O & 1.9835 & 9.9998 & 1.6438 & 33 & O & 6.6118 & 0.7426 & 12.9368 \\
34 & O & 13.6430 & 19.1926 & 0.4156 & 35 & O & 3.5638 & 19.2453 & 6.2613 & 36 & O & 16.7563 & 0.7843 & 7.1379 \\
37 & O & 13.6605 & 10.7336 & 0.3812 & 38 & O & 6.6540 & 9.2303 & 12.9335 & 39 & O & 16.7664 & 9.1765 & 7.0512 \\
40 & O & 3.5487 & 10.6713 & 6.2521 & 41 & O & 6.5095 & 19.0058 & 10.8040 & 42 & O & 13.5422 & 0.9230 & 2.5360 \\
43 & O & 3.6314 & 0.9692 & 4.1238 & 44 & O & 16.6141 & 18.9921 & 9.2298 & 45 & O & 13.8100 & 9.0664 & 2.4943 \\
46 & O & 6.5114 & 10.9082 & 10.8100 & 47 & O & 16.6703 & 10.9020 & 9.1287 & 48 & O & 3.6654 & 9.0098 & 4.1286 \\
49 & O & 5.2433 & 1.4307 & 10.7843 & 50 & O & 15.1020 & 18.6824 & 2.5472 & 51 & O & 4.9376 & 18.5845 & 4.0991 \\
52 & O & 15.4695 & 1.4552 & 9.3581 & 53 & O & 15.0621 & 11.3883 & 2.5270 & 54 & O & 5.2602 & 8.5707 & 10.7774 \\
55 & O & 15.3713 & 8.5990 & 9.2287 & 56 & O & 4.9197 & 11.3406 & 4.0894 & 57 & O & 5.9687 & 2.4735 & 1.4614 \\
58 & O & 14.2827 & 17.4354 & 11.9296 & 59 & O & 4.1379 & 17.4694 & 8.1431 & 60 & O & 16.0329 & 2.5851 & 5.3126 \\
61 & O & 14.3883 & 12.4198 & 11.8580 & 62 & O & 5.9952 & 7.5055 & 1.4709 & 63 & O & 16.0331 & 7.4806 & 5.1439 \\
64 & O & 4.0990 & 12.4586 & 8.1353 & 65 & O & 4.1058 & 0.8154 & 0.4778 & 66 & O & 16.1680 & 19.0775 & 12.9292 \\
67 & O & 6.0787 & 18.9822 & 7.0700 & 68 & O & 14.2137 & 0.9484 & 6.4189 & 69 & O & 16.1976 & 10.7527 & 12.9320 \\
70 & O & 4.1306 & 9.0912 & 0.3605 & 71 & O & 14.2330 & 9.0972 & 6.2965 & 72 & O & 6.0633 & 10.9970 & 7.0375 \\
73 & O & 6.0747 & -0.1204 & 2.0053 & 74 & O & 14.2587 & 0.1025 & 11.3422 & 75 & O & 4.2451 & 0.1445 & 8.6817 \\
76 & O & 16.0470 & 0.0066 & 4.7010 & 77 & O & 14.2785 & 9.8221 & 11.3456 & 78 & O & 5.9857 & 10.1154 & 1.9693 \\
79 & O & 16.0755 & 10.1010 & 4.6538 & 80 & O & 4.2827 & 9.8673 & 8.6703 & 81 & O & 2.2983 & 2.5827 & 1.3620 \\
82 & O & 17.9561 & 17.2988 & 12.0608 & 83 & O & 7.8890 & 17.3182 & 8.0931 & 84 & O & 12.3743 & 2.5127 & 5.3471 \\
85 & O & 17.9486 & 12.5170 & 11.9675 & 86 & O & 2.3414 & 7.3642 & 1.3148 & 87 & O & 12.3378 & 7.3081 & 5.5826 \\
88 & O & 7.9183 & 12.5752 & 8.0992 & 89 & O & 1.7265 & 0.9792 & 12.6943 & 90 & O & 18.5202 & 18.8450 & 0.7814 \\
91 & O & 8.5237 & 18.8023 & 5.9974 & 92 & O & 11.7152 & 0.9078 & 7.3455 & 93 & O & 18.6117 & 10.9821 & 0.6682 \\
94 & O & 1.7100 & 8.9294 & 12.6280 & 95 & O & 11.8193 & 9.2437 & 7.3782 & 96 & O & 8.5082 & 11.1289 & 5.9708 \\
97 & O & 2.6654 & 1.6086 & 10.2648 & 98 & O & 17.6100 & 18.3130 & 3.2515 & 99 & O & 7.5126 & 18.2305 & 3.5916 \\
100 & O & 12.8690 & 1.6016 & 9.6389 & 101 & O & 17.6365 & 11.5926 & 3.0893 & 102 & O & 2.6951 & 8.3607 & 10.2022 \\
103 & O & 12.7883 & 8.2969 & 9.7157 & 104 & O & 7.4867 & 11.6485 & 3.5538 & 105 & O & 1.5971 & 19.1426 & 10.6779 \\
106 & O & 18.6254 & 0.7777 & 2.7229 & 107 & O & 8.3312 & 0.7826 & 4.1192 & 108 & O & 11.9393 & 19.0522 & 9.3415 \\
109 & O & 18.5439 & 9.1551 & 2.6310 & 110 & O & 1.7034 & 10.7696 & 10.6791 & 111 & O & 11.9382 & 10.7997 & 9.5289 \\
112 & O & 8.2153 & 9.1748 & 4.1693 & 113 & O & 4.3771 & 2.8253 & 8.7128 & 114 & O & 15.6649 & 17.2660 & 4.6953 \\
115 & O & 5.6793 & 17.1454 & 2.0326 & 116 & O & 14.4614 & 2.7829 & 11.3737 & 117 & O & 15.8527 & 12.7738 & 4.6032 \\
118 & O & 4.4725 & 7.1868 & 8.6750 & 119 & O & 14.4871 & 7.1233 & 11.2390 & 120 & O & 5.6667 & 12.7746 & 2.0205 \\
121 & O & 10.0169 & 17.2261 & 9.7153 & 122 & O & 10.2506 & 2.6131 & 3.7349 & 123 & O & 0.0774 & 2.8084 & 2.8499 \\
124 & O & 20.1279 & 17.1337 & 10.4946 & 125 & O & 10.2056 & 7.4277 & 3.6561 & 126 & O & 10.0810 & 12.7178 & 9.6602 \\
127 & O & 20.1718 & 12.7303 & 10.4771 & 128 & O & 0.1168 & 7.2344 & 2.7718 & 129 & O & 7.6491 & 16.5927 & 10.6503 \\
130 & O & 12.5959 & 3.3787 & 2.8365 & 131 & O & 2.4288 & 3.3373 & 3.9230 & 132 & O & 17.7703 & 16.6045 & 9.4696 \\
133 & O & 12.7970 & 6.6110 & 2.7711 & 134 & O & 7.7262 & 13.2858 & 10.6643 & 135 & O & 17.8447 & 13.2764 & 9.4019 \\
136 & O & 2.3951 & 6.6742 & 3.9152 & 137 & O & 8.8132 & 14.9562 & 8.8910 & 138 & O & 11.3854 & 4.9106 & 4.6544 \\
139 & O & 1.4261 & 4.9903 & 2.0820 & 140 & O & 18.8201 & 14.9220 & 11.2590 & 141 & O & 6.3446 & 17.3307 & 12.8419 \\
142 & O & 13.8096 & 2.6654 & 0.5694 & 143 & O & 3.7529 & 2.7052 & 6.1334 & 144 & O & 16.4605 & 17.2581 & 7.2300 \\
145 & O & 13.9265 & 7.4133 & 0.4522 & 146 & O & 6.3551 & 12.6055 & 12.8290 & 147 & O & 16.5484 & 12.6833 & 7.1609 \\
148 & O & 3.7396 & 7.2561 & 6.1238 & 149 & O & 5.0030 & 16.8257 & 10.5970 & 150 & O & 15.2356 & 2.9563 & 2.7816 \\
151 & O & 5.0976 & 3.1791 & 3.8977 & 152 & O & 15.1156 & 16.8277 & 9.4582 & 153 & O & 15.4237 & 6.9712 & 2.5760 \\
154 & O & 5.0785 & 13.1256 & 10.5476 & 155 & O & 15.1927 & 13.1000 & 9.4028 & 156 & O & 5.0423 & 6.7581 & 3.8621 \\
157 & O & 5.9534 & 14.9617 & 0.5897 & 158 & O & 14.1788 & 5.0009 & 12.7439 & 159 & O & 4.5302 & 4.9867 & 7.2455 \\
160 & O & 15.9330 & 14.9849 & 5.9889 & 161 & O & 3.8958 & 16.5893 & 0.1157 & 162 & O & 16.2582 & 3.4076 & 13.2555 \\
163 & O & 6.2836 & 2.9892 & 6.8648 & 164 & O & 13.9386 & 16.6469 & 6.6101 & 165 & O & 16.3239 & 6.5694 & 13.0653 \\
166 & O & 3.8971 & 13.3193 & 0.1002 & 167 & O & 14.0319 & 13.1664 & 6.5099 & 168 & O & 6.2945 & 6.9243 & 6.7380 \\
169 & O & 1.8086 & 14.9467 & 0.4511 & 170 & O & 18.4212 & 4.9413 & 12.8962 & 171 & O & 8.0593 & 4.9740 & 7.2011 \\
172 & O & 11.9748 & 14.8456 & 6.2398 & 173 & O & 1.5182 & 17.2710 & 12.5620 & 174 & O & 18.5989 & 2.6400 & 0.8506 \\
175 & O & 8.7012 & 2.7565 & 5.8502 & 176 & O & 11.5353 & 17.1069 & 7.5675 & 177 & O & 18.6207 & 7.2667 & 0.7991 \\
178 & O & 1.5109 & 12.6168 & 12.5765 & 179 & O & 11.6852 & 12.5668 & 7.5625 & 180 & O & 8.7693 & 7.1860 & 5.8552 \\
181 & O & 2.4215 & 16.6993 & 10.0770 & 182 & O & 17.7927 & 3.2110 & 3.3664 & 183 & O & 7.6910 & 3.2385 & 3.3905 \\
184 & O & 12.5591 & 16.5791 & 10.0269 & 185 & O & 17.8985 & 6.6826 & 3.3601 & 186 & O & 2.4719 & 13.2413 & 10.1357 \\
187 & O & 12.6306 & 13.2907 & 9.9974 & 188 & O & 7.6461 & 6.7038 & 3.4640 & 189 & O & 4.0622 & 14.9684 & 8.9198 \\
190 & O & 16.0662 & 5.0037 & 4.2946 & 191 & O & 6.0867 & 4.9831 & 2.1948 & 192 & O & 14.3270 & 14.9384 & 11.1500 \\
193 & Si & 8.6826 & 1.3064 & 9.2522 & 194 & Si & 11.6655 & 18.5102 & 4.1273 & 195 & Si & 1.5082 & 18.5644 & 2.5936 \\
196 & Si & 18.7676 & 1.3172 & 10.8663 & 197 & Si & 11.6249 & 11.2014 & 4.0753 & 198 & Si & 8.6321 & 8.6566 & 9.2047 \\
199 & Si & 18.7953 & 8.5999 & 10.7707 & 200 & Si & 1.5347 & 11.2807 & 2.5415 & 201 & Si & 6.5622 & 0.6406 & 11.3159 \\
202 & Si & 13.6807 & 19.2950 & 2.0397 & 203 & Si & 3.5998 & 19.3359 & 4.6380 & 204 & Si & 16.7381 & 0.6302 & 8.7573 \\
205 & Si & 13.7269 & 10.6102 & 2.0060 & 206 & Si & 6.5826 & 9.3543 & 11.3135 & 207 & Si & 16.7195 & 9.3369 & 8.6679 \\
208 & Si & 3.5996 & 10.5617 & 4.6286 & 209 & Si & 5.6803 & 0.9821 & 0.8839 & 210 & Si & 14.6008 & 18.9266 & 12.4962 \\
211 & Si & 4.5157 & 18.9354 & 7.5471 & 212 & Si & 15.7578 & 1.0814 & 5.8815 & 213 & Si & 14.6413 & 10.9403 & 12.4761 \\
214 & Si & 5.6866 & 8.9779 & 0.8538 & 215 & Si & 15.7727 & 8.9603 & 5.7679 & 216 & Si & 4.5069 & 11.0003 & 7.5312 \\
217 & Si & 2.5186 & 1.0916 & 0.7310 & 218 & Si & 17.7585 & 18.7825 & 12.7199 & 219 & Si & 7.6639 & 18.7674 & 7.3780 \\
220 & Si & 12.6337 & 1.0466 & 6.0025 & 221 & Si & 17.7794 & 11.0408 & 12.6473 & 222 & Si & 2.5460 & 8.8440 & 0.6499 \\
223 & Si & 12.6417 & 8.8566 & 6.0207 & 224 & Si & 7.6547 & 11.1479 & 7.3524 & 225 & Si & 1.5296 & 0.8004 & 11.0925 \\
226 & Si & 18.7311 & 19.1062 & 2.3768 & 227 & Si & 8.6135 & 19.1190 & 4.3989 & 228 & Si & 11.6906 & 0.7011 & 8.9632 \\
229 & Si & 18.7471 & 10.7315 & 2.2744 & 230 & Si & 1.5620 & 9.1813 & 11.0246 & 231 & Si & 11.6704 & 9.2892 & 8.9865 \\
232 & Si & 8.5645 & 10.7488 & 4.3813 & 233 & Si & 4.1346 & 1.4842 & 9.5928 & 234 & Si & 16.1078 & 18.5571 & 3.8191 \\
235 & Si & 6.0482 & 18.4540 & 2.9182 & 236 & Si & 14.2727 & 1.4620 & 10.4582 & 237 & Si & 16.1528 & 11.4393 & 3.7315 \\
238 & Si & 4.1782 & 8.5133 & 9.5627 & 239 & Si & 14.2806 & 8.5050 & 10.4189 & 240 & Si & 6.0164 & 11.4504 & 2.8932 \\
241 & Si & 8.5989 & 16.5148 & 9.3273 & 242 & Si & 11.6305 & 3.3974 & 4.1621 & 243 & Si & 1.5505 & 3.4306 & 2.5481 \\
244 & Si & 18.6720 & 16.4902 & 10.8293 & 245 & Si & 8.6369 & 13.3885 & 9.3163 & 246 & Si & 18.7048 & 13.3634 & 10.7872 \\
247 & Si & 1.5685 & 6.5590 & 2.5133 & 248 & Si & 6.3765 & 17.4350 & 11.2164 & 249 & Si & 13.7898 & 2.4949 & 2.1911 \\
250 & Si & 3.7283 & 2.5493 & 4.5105 & 251 & Si & 16.5011 & 17.4150 & 8.8518 & 252 & Si & 13.9407 & 7.4877 & 2.0967 \\
253 & Si & 6.4176 & 12.4830 & 11.2066 & 254 & Si & 16.5658 & 12.4892 & 8.7770 & 255 & Si & 3.7130 & 7.4274 & 4.5026 \\
256 & Si & 5.4586 & 16.5052 & 0.5622 & 257 & Si & 14.6883 & 3.4620 & 12.8280 & 258 & Si & 4.7409 & 3.3873 & 7.2369 \\
259 & Si & 15.4925 & 16.5355 & 6.1308 & 260 & Si & 14.7375 & 6.5245 & 12.7383 & 261 & Si & 5.4596 & 13.4165 & 0.5502 \\
262 & Si & 15.5797 & 13.4061 & 6.0640 & 263 & Si & 4.7657 & 6.5854 & 7.1985 & 264 & Si & 2.2966 & 16.4996 & 0.3954 \\
265 & Si & 17.8633 & 3.4128 & 12.9950 & 266 & Si & 7.8536 & 3.3707 & 7.0860 & 267 & Si & 12.3475 & 16.4236 & 6.3306 \\
268 & Si & 17.9364 & 6.4983 & 12.9161 & 269 & Si & 2.2996 & 13.3940 & 0.3981 & 270 & Si & 12.4221 & 13.2834 & 6.2987 \\
271 & Si & 7.8621 & 6.5832 & 7.0515 & 272 & Si & 1.3609 & 17.5588 & 10.9612 & 273 & Si & 18.8322 & 2.3658 & 2.4428 \\
274 & Si & 8.7374 & 2.3542 & 4.2668 & 275 & Si & 11.5247 & 17.4865 & 9.1564 & 276 & Si & 18.8470 & 7.5763 & 2.3832 \\
277 & Si & 1.4070 & 12.3414 & 10.9716 & 278 & Si & 11.5872 & 12.3577 & 9.1747 & 279 & Si & 8.7411 & 7.6223 & 4.2604 \\
280 & Si & 3.9065 & 16.5058 & 9.4346 & 281 & Si & 16.2797 & 3.4330 & 3.9347 & 282 & Si & 6.2128 & 3.4547 & 2.7375 \\
283 & Si & 14.0659 & 16.4635 & 10.6441 & 284 & Si & 16.3428 & 6.5449 & 3.8435 & 285 & Si & 3.9306 & 13.4271 & 9.4329 \\
286 & Si & 14.1390 & 13.4174 & 10.6021 & 287 & Si & 6.2052 & 6.5150 & 2.7485 & 288 & Al & 11.6527 & 6.5584 & 4.0655 \\
289 & Rh & 10.6661 & 4.6589 & 8.8779 & 290 & Co & 12.0860 & 5.8655 & 7.0252 & 291 & Co & 12.3194 & 6.2409 & 9.1603 \\
292 & Co & 12.6447 & 3.9888 & 7.9578 & &&&& & &&&& \\
\end{longtable}}
{\footnotesize
\begin{longtable}{rlrrr@{\hspace{1.2em}}rlrrr@{\hspace{1.2em}}rlrrr}
\caption{\label{tab:coords_cozsm}Cartesian coordinates (\AA) of the optimized CO/\zsm~model (294 atoms) in an orthorhombic cell with $a=20.265$, $b=19.917$ and $c=13.372$~\AA.}\\
\hline\hline No. & Atom & $x$ & $y$ & $z$ & No. & Atom & $x$ & $y$ & $z$ & No. & Atom & $x$ & $y$ & $z$ \\ \hline\endfirsthead
\hline\hline No. & Atom & $x$ & $y$ & $z$ & No. & Atom & $x$ & $y$ & $z$ & No. & Atom & $x$ & $y$ & $z$ \\ \hline\endhead
\hline\hline\endlastfoot
1 & O & 10.3611 & 1.0217 & 9.5038 & 2 & O & 10.0285 & 18.9532 & 3.8450 & 3 & O & 20.1512 & 18.7745 & 2.7840 \\
4 & O & 0.2091 & 1.3013 & 10.5199 & 5 & O & 9.9673 & 10.9301 & 3.8672 & 6 & O & 10.3162 & 8.9384 & 9.5806 \\
7 & O & 0.1797 & 8.7945 & 10.5012 & 8 & O & 20.1012 & 11.1166 & 2.8441 & 9 & O & 8.0666 & 1.2007 & 10.7312 \\
10 & O & 12.3353 & 18.5264 & 2.5934 & 11 & O & 2.1804 & 18.7218 & 4.1199 & 12 & O & 18.2004 & 1.1118 & 9.2502 \\
13 & O & 12.2583 & 11.1448 & 2.5688 & 14 & O & 8.0104 & 8.7408 & 10.7645 & 15 & O & 18.1485 & 8.8152 & 9.2332 \\
16 & O & 2.1255 & 11.1347 & 4.1523 & 17 & O & 8.4788 & 2.6155 & 8.4935 & 18 & O & 11.7181 & 17.1248 & 4.7985 \\
19 & O & 1.8978 & 17.2751 & 1.9128 & 20 & O & 18.3616 & 2.6552 & 11.4048 & 21 & O & 11.9087 & 12.4233 & 4.8817 \\
22 & O & 8.4660 & 7.3345 & 8.5320 & 23 & O & 18.4394 & 7.3542 & 11.4477 & 24 & O & 1.8527 & 12.6320 & 1.9804 \\
25 & O & 8.2058 & -0.0267 & 8.3478 & 26 & O & 12.3448 & 19.6870 & 4.9784 & 27 & O & 2.0606 & 19.9368 & 1.7741 \\
28 & O & 18.4584 & 0.0069 & 11.6822 & 29 & O & 12.1858 & 9.7567 & 4.8138 & 30 & O & 8.1668 & 9.9864 & 8.4007 \\
31 & O & 18.3508 & 10.0211 & 11.6002 & 32 & O & 1.9775 & 9.9684 & 1.7618 & 33 & O & 6.6104 & 0.8010 & 12.9272 \\
34 & O & 13.6496 & 19.1838 & 0.3497 & 35 & O & 3.5898 & 19.2336 & 6.2989 & 36 & O & 16.7417 & 0.8072 & 7.0798 \\
37 & O & 13.6609 & 10.7609 & 0.3581 & 38 & O & 6.6188 & 9.2270 & 12.9737 & 39 & O & 16.7216 & 9.1700 & 7.0272 \\
40 & O & 3.5882 & 10.7300 & 6.3123 & 41 & O & 6.4227 & 19.0381 & 10.8239 & 42 & O & 13.6010 & 0.9300 & 2.4648 \\
43 & O & 3.7044 & 0.9818 & 4.1786 & 44 & O & 16.4937 & 18.9963 & 9.1438 & 45 & O & 13.9342 & 9.0634 & 2.4304 \\
46 & O & 6.4604 & 10.8971 & 10.8582 & 47 & O & 16.5135 & 10.9137 & 9.0884 & 48 & O & 3.7502 & 9.0338 & 4.2166 \\
49 & O & 5.4442 & 1.5747 & 10.6619 & 50 & O & 15.0182 & 18.5996 & 2.5238 & 51 & O & 4.8609 & 18.5359 & 4.0700 \\
52 & O & 15.5796 & 1.5303 & 9.3894 & 53 & O & 14.9087 & 11.4971 & 2.5866 & 54 & O & 5.3741 & 8.4758 & 10.7455 \\
55 & O & 15.5136 & 8.4971 & 9.3144 & 56 & O & 4.7788 & 11.4551 & 4.0433 & 57 & O & 5.9203 & 2.4827 & 1.4805 \\
58 & O & 14.3315 & 17.5273 & 11.7886 & 59 & O & 4.0469 & 17.5114 & 8.2544 & 60 & O & 16.1033 & 2.4962 & 5.1406 \\
61 & O & 14.3413 & 12.4025 & 11.7825 & 62 & O & 5.9055 & 7.5705 & 1.5419 & 63 & O & 16.0448 & 7.5372 & 5.0385 \\
64 & O & 4.0409 & 12.3855 & 8.3142 & 65 & O & 4.0629 & 0.9714 & 0.3029 & 66 & O & 16.1784 & 19.1581 & 12.8352 \\
67 & O & 6.0722 & 18.8668 & 7.1417 & 68 & O & 14.2132 & 1.0363 & 6.3784 & 69 & O & 16.2011 & 10.8536 & 12.9229 \\
70 & O & 4.0757 & 9.1188 & 0.3533 & 71 & O & 14.1830 & 8.9351 & 6.3642 & 72 & O & 6.0796 & 11.0736 & 7.1553 \\
73 & O & 5.8693 & -0.1351 & 1.9272 & 74 & O & 14.2071 & 0.2073 & 11.3055 & 75 & O & 4.2818 & 0.2050 & 8.6901 \\
76 & O & 15.9504 & -0.1217 & 4.7160 & 77 & O & 14.3212 & 9.7807 & 11.3590 & 78 & O & 5.9034 & 10.1936 & 1.9678 \\
79 & O & 15.8862 & 10.1743 & 4.7117 & 80 & O & 4.3157 & 9.7636 & 8.6653 & 81 & O & 2.2742 & 2.6499 & 1.3790 \\
82 & O & 17.8889 & 17.3328 & 11.8771 & 83 & O & 7.9220 & 17.2313 & 8.1288 & 84 & O & 12.4242 & 2.4809 & 5.1049 \\
85 & O & 17.9562 & 12.6280 & 11.9625 & 86 & O & 2.3553 & 7.3558 & 1.3741 & 87 & O & 12.2710 & 7.1942 & 5.6143 \\
88 & O & 7.9341 & 12.6572 & 8.2085 & 89 & O & 1.5583 & 1.0225 & 12.7741 & 90 & O & 18.5363 & 18.7396 & 0.6596 \\
91 & O & 8.4887 & 18.7033 & 6.0047 & 92 & O & 11.6735 & 1.0424 & 7.1877 & 93 & O & 18.6278 & 11.0787 & 0.6348 \\
94 & O & 1.6052 & 8.9578 & 12.7373 & 95 & O & 11.7055 & 9.1838 & 7.3143 & 96 & O & 8.5337 & 11.1983 & 6.0881 \\
97 & O & 2.8095 & 1.5442 & 10.4793 & 98 & O & 17.5948 & 18.4267 & 3.1289 & 99 & O & 7.4684 & 18.4041 & 3.5582 \\
100 & O & 12.9444 & 1.5999 & 9.4060 & 101 & O & 17.5254 & 11.4695 & 3.0353 & 102 & O & 2.7594 & 8.4389 & 10.3936 \\
103 & O & 12.8780 & 8.3614 & 9.5716 & 104 & O & 7.4188 & 11.5278 & 3.7084 & 105 & O & 1.7646 & 19.0654 & 10.8734 \\
106 & O & 18.4659 & 0.8906 & 2.3544 & 107 & O & 8.1797 & 0.8965 & 4.3923 & 108 & O & 12.1105 & 18.9969 & 8.9732 \\
109 & O & 18.4158 & 9.0744 & 2.3795 & 110 & O & 1.8154 & 10.8642 & 10.8531 & 111 & O & 12.1177 & 10.8936 & 9.3161 \\
112 & O & 8.1111 & 9.0860 & 4.5007 & 113 & O & 4.2164 & 2.8910 & 8.7437 & 114 & O & 15.8296 & 17.1155 & 4.5484 \\
115 & O & 5.7469 & 17.1059 & 2.0587 & 116 & O & 14.3098 & 2.8946 & 11.2367 & 117 & O & 15.9445 & 12.8481 & 4.5809 \\
118 & O & 4.2920 & 7.0837 & 8.7794 & 119 & O & 14.3485 & 7.0706 & 11.2056 & 120 & O & 5.8470 & 12.8735 & 2.1135 \\
121 & O & 10.1239 & 17.3057 & 9.6474 & 122 & O & 10.1382 & 2.5901 & 3.7462 & 123 & O & 0.0052 & 2.8095 & 2.8084 \\
124 & O & 20.1910 & 17.1821 & 10.4803 & 125 & O & 10.1094 & 7.4296 & 3.7423 & 126 & O & 10.1566 & 12.6669 & 9.7054 \\
127 & O & 20.2441 & 12.7800 & 10.5501 & 128 & O & 0.0832 & 7.2851 & 2.7737 & 129 & O & 7.8076 & 16.7442 & 10.7577 \\
130 & O & 12.3994 & 3.3110 & 2.6017 & 131 & O & 2.3203 & 3.2574 & 3.9831 & 132 & O & 17.8994 & 16.7189 & 9.2744 \\
133 & O & 12.6739 & 6.7182 & 2.7561 & 134 & O & 7.8367 & 13.2055 & 10.8173 & 135 & O & 17.9621 & 13.1547 & 9.3418 \\
136 & O & 2.3314 & 6.7715 & 4.0003 & 137 & O & 8.9169 & 14.9631 & 9.1003 & 138 & O & 11.3673 & 4.8631 & 4.5565 \\
139 & O & 1.4034 & 5.0179 & 2.1959 & 140 & O & 18.8099 & 14.9780 & 11.1036 & 141 & O & 6.3435 & 17.3537 & 12.8685 \\
142 & O & 13.8140 & 2.6320 & 0.4549 & 143 & O & 3.7440 & 2.7413 & 6.1546 & 144 & O & 16.4324 & 17.2885 & 7.1161 \\
145 & O & 13.8271 & 7.3632 & 0.4238 & 146 & O & 6.3465 & 12.5677 & 12.9068 & 147 & O & 16.5689 & 12.7247 & 7.1483 \\
148 & O & 3.7497 & 7.2724 & 6.1940 & 149 & O & 5.1478 & 16.7330 & 10.5713 & 150 & O & 15.0636 & 3.1209 & 2.7493 \\
151 & O & 4.9964 & 3.2737 & 3.8759 & 152 & O & 15.2347 & 16.6852 & 9.3974 & 153 & O & 15.3287 & 6.8312 & 2.5378 \\
154 & O & 5.1895 & 13.2113 & 10.5911 & 155 & O & 15.3023 & 13.2430 & 9.4312 & 156 & O & 4.9760 & 6.6978 & 3.9086 \\
157 & O & 5.8255 & 14.9667 & 0.5117 & 158 & O & 14.4910 & 4.9931 & 12.8068 & 159 & O & 4.6193 & 4.9943 & 7.2127 \\
160 & O & 15.6583 & 14.9732 & 6.0884 & 161 & O & 3.8643 & 16.7454 & 0.1857 & 162 & O & 16.2951 & 3.0429 & 13.0365 \\
163 & O & 6.2619 & 2.9055 & 7.0201 & 164 & O & 13.8909 & 16.9354 & 6.3701 & 165 & O & 16.3142 & 6.9637 & 12.9852 \\
166 & O & 3.8847 & 13.1284 & 0.3113 & 167 & O & 14.0214 & 12.8802 & 6.4475 & 168 & O & 6.2851 & 7.0610 & 7.0037 \\
169 & O & 1.9552 & 14.9408 & 0.7299 & 170 & O & 18.0588 & 4.9954 & 12.4991 & 171 & O & 7.8894 & 4.9781 & 7.5829 \\
172 & O & 12.2706 & 14.8272 & 5.8998 & 173 & O & 1.4064 & 17.1189 & 12.6677 & 174 & O & 18.7404 & 2.9265 & 0.6637 \\
175 & O & 8.6435 & 3.0673 & 5.8696 & 176 & O & 11.5079 & 16.8621 & 7.4624 & 177 & O & 18.7230 & 7.0245 & 0.7138 \\
178 & O & 1.4578 & 12.7154 & 12.7291 & 179 & O & 11.5950 & 12.8020 & 7.4991 & 180 & O & 8.6856 & 6.8986 & 5.9006 \\
181 & O & 2.5125 & 16.6127 & 10.2690 & 182 & O & 17.6804 & 3.2948 & 3.1099 & 183 & O & 7.6023 & 3.2903 & 3.4091 \\
184 & O & 12.6509 & 16.5906 & 9.9042 & 185 & O & 17.8502 & 6.6418 & 3.2525 & 186 & O & 2.5565 & 13.3389 & 10.3499 \\
187 & O & 12.7020 & 13.3858 & 9.8822 & 188 & O & 7.5718 & 6.7093 & 3.4740 & 189 & O & 4.0714 & 14.9554 & 8.9212 \\
190 & O & 16.0791 & 5.0016 & 4.3478 & 191 & O & 6.0282 & 5.0164 & 2.1520 & 192 & O & 14.3188 & 14.9757 & 11.2022 \\
193 & Si & 8.7636 & 1.2023 & 9.2561 & 194 & Si & 11.5933 & 18.5737 & 4.0541 & 195 & Si & 1.4981 & 18.6787 & 2.6348 \\
196 & Si & 18.8671 & 1.2643 & 10.7323 & 197 & Si & 11.5718 & 11.0582 & 4.0502 & 198 & Si & 8.7230 & 8.7495 & 9.2974 \\
199 & Si & 18.8410 & 8.7477 & 10.7131 & 200 & Si & 1.4466 & 11.2099 & 2.6687 & 201 & Si & 6.6332 & 0.6705 & 11.3063 \\
202 & Si & 13.6475 & 19.2928 & 1.9765 & 203 & Si & 3.5863 & 19.3492 & 4.6770 & 204 & Si & 16.7493 & 0.6283 & 8.6950 \\
205 & Si & 13.6848 & 10.6010 & 1.9822 & 206 & Si & 6.6109 & 9.3417 & 11.3520 & 207 & Si & 16.7314 & 9.3596 & 8.6414 \\
208 & Si & 3.5667 & 10.5853 & 4.6936 & 209 & Si & 5.6135 & 1.0296 & 0.8272 & 210 & Si & 14.6060 & 18.9986 & 12.4157 \\
211 & Si & 4.5100 & 18.9329 & 7.6097 & 212 & Si & 15.7503 & 1.0569 & 5.8093 & 213 & Si & 14.6418 & 10.9550 & 12.4515 \\
214 & Si & 5.6238 & 9.0243 & 0.8799 & 215 & Si & 15.7040 & 8.9509 & 5.7627 & 216 & Si & 4.5174 & 10.9901 & 7.6237 \\
217 & Si & 2.4984 & 1.1715 & 0.7223 & 218 & Si & 17.7544 & 18.7889 & 12.6070 & 219 & Si & 7.6654 & 18.6768 & 7.4103 \\
220 & Si & 12.6581 & 1.0798 & 5.8758 & 221 & Si & 17.7794 & 11.1443 & 12.6235 & 222 & Si & 2.5094 & 8.8468 & 0.7171 \\
223 & Si & 12.5972 & 8.7452 & 6.0133 & 224 & Si & 7.6716 & 11.2244 & 7.4673 & 225 & Si & 1.5878 & 0.7400 & 11.1686 \\
226 & Si & 18.6922 & 19.2008 & 2.2164 & 227 & Si & 8.5453 & 19.2257 & 4.4579 & 228 & Si & 11.7549 & 0.6558 & 8.7727 \\
229 & Si & 18.6723 & 10.6736 & 2.2150 & 230 & Si & 1.5925 & 9.2754 & 11.1369 & 231 & Si & 11.7240 & 9.3674 & 8.9202 \\
232 & Si & 8.5130 & 10.6627 & 4.5418 & 233 & Si & 4.1870 & 1.5285 & 9.6298 & 234 & Si & 16.0950 & 18.5033 & 3.7401 \\
235 & Si & 5.9869 & 18.4807 & 2.8942 & 236 & Si & 14.2785 & 1.5261 & 10.3651 & 237 & Si & 16.0632 & 11.4640 & 3.7337 \\
238 & Si & 4.1881 & 8.4649 & 9.6326 & 239 & Si & 14.3166 & 8.4855 & 10.4015 & 240 & Si & 5.9871 & 11.4848 & 2.9516 \\
241 & Si & 8.6938 & 16.5500 & 9.4017 & 242 & Si & 11.5610 & 3.3629 & 4.0130 & 243 & Si & 1.4940 & 3.4377 & 2.5854 \\
244 & Si & 18.7055 & 16.5493 & 10.6907 & 245 & Si & 8.7106 & 13.3831 & 9.4500 & 246 & Si & 18.7509 & 13.3902 & 10.7499 \\
247 & Si & 1.5434 & 6.5963 & 2.5805 & 248 & Si & 6.4305 & 17.4656 & 11.2473 & 249 & Si & 13.7113 & 2.5107 & 2.0766 \\
250 & Si & 3.6902 & 2.5683 & 4.5384 & 251 & Si & 16.5260 & 17.4181 & 8.7369 & 252 & Si & 13.8888 & 7.4704 & 2.0658 \\
253 & Si & 6.4576 & 12.4696 & 11.2877 & 254 & Si & 16.5888 & 12.5084 & 8.7592 & 255 & Si & 3.7002 & 7.4463 & 4.5746 \\
256 & Si & 5.4352 & 16.5362 & 0.5736 & 257 & Si & 14.7299 & 3.3988 & 12.7285 & 258 & Si & 4.7184 & 3.3893 & 7.2843 \\
259 & Si & 15.4482 & 16.5710 & 6.0282 & 260 & Si & 14.7517 & 6.5821 & 12.7206 & 261 & Si & 5.4633 & 13.3924 & 0.6273 \\
262 & Si & 15.5372 & 13.3641 & 6.0604 & 263 & Si & 4.7427 & 6.5989 & 7.2970 & 264 & Si & 2.2874 & 16.5170 & 0.5302 \\
265 & Si & 17.8606 & 3.4075 & 12.7537 & 266 & Si & 7.8107 & 3.3915 & 7.2243 & 267 & Si & 12.3521 & 16.4317 & 6.1314 \\
268 & Si & 17.8836 & 6.5840 & 12.7654 & 269 & Si & 2.2974 & 13.3592 & 0.5970 & 270 & Si & 12.4475 & 13.2356 & 6.1762 \\
271 & Si & 7.8308 & 6.5727 & 7.2342 & 272 & Si & 1.4098 & 17.4918 & 11.0764 & 273 & Si & 18.7819 & 2.4820 & 2.2340 \\
274 & Si & 8.6369 & 2.4646 & 4.3504 & 275 & Si & 11.6089 & 17.4369 & 8.9893 & 276 & Si & 18.8209 & 7.5031 & 2.2711 \\
277 & Si & 1.4579 & 12.4268 & 11.1239 & 278 & Si & 11.6448 & 12.4467 & 9.0891 & 279 & Si & 8.6501 & 7.5363 & 4.3784 \\
280 & Si & 3.9453 & 16.4757 & 9.5026 & 281 & Si & 16.2265 & 3.4618 & 3.8322 & 282 & Si & 6.1370 & 3.4980 & 2.7301 \\
283 & Si & 14.1320 & 16.4711 & 10.5759 & 284 & Si & 16.3124 & 6.5205 & 3.7930 & 285 & Si & 3.9678 & 13.4477 & 9.5401 \\
286 & Si & 14.1721 & 13.4759 & 10.5801 & 287 & Si & 6.1290 & 6.5262 & 2.7675 & 288 & Al & 11.5658 & 6.5421 & 4.0646 \\
289 & Rh & 10.6156 & 4.8082 & 9.2837 & 290 & Co & 12.0913 & 5.6660 & 7.0605 & 291 & Co & 12.4240 & 6.3012 & 9.1085 \\
292 & Co & 12.4980 & 3.8742 & 8.2254 & 293 & O & 10.9648 & 3.8134 & 12.1060 & 294 & C & 10.6950 & 4.2276 & 11.0379 \\
\end{longtable}}
\clearpage
\twocolumngrid

\maketitle

\end{document}